\documentclass[pdflatex,iicol,sn-nature]{sn-jnl}
\usepackage[T1]{fontenc}
\usepackage[utf8]{inputenc}
\usepackage{graphicx}
\usepackage{amsmath,amssymb,amsfonts}
\usepackage{booktabs,array,rotating}
\usepackage[full]{textcomp}
\usepackage{iftex}
\ifPDFTeX\pdfminorversion=7\fi
\ifXeTeX\AtBeginDocument{}\fi
\setcitestyle{super,comma}
\hypersetup{pdfauthor={},hidelinks}
\usepackage{reference-twocol}
\makeatletter
\g@addto@macro\ps@titlepage{%
  \def\@oddfoot{%
    \parbox[b]{\textwidth}{%
      \normalfont\footnotesize\raggedright
      $^{\dagger}$ These authors contributed equally to this work\\
      $^{*}$ Corresponding author:
      \href{mailto:litf@tsinghua.edu.cn}{litf@tsinghua.edu.cn}\\
      $^{\S}$ Corresponding author:
      \href{mailto:liuyl@baqis.ac.cn}{liuyl@baqis.ac.cn}
    }%
  }%
  \let\@evenfoot\@oddfoot
}
\makeatother
\usepackage{xcolor}
\usepackage{soul}
\sethlcolor{yellow}

\begin{document}
\title{High-yield fabrication, stable packaging and ground-state cooling of phononic-crystal resonators}
\author{
  \textbf{Yanlin Chen}$^{1,2,3,\dagger}$, 
  \textbf{Wenyan Wang}$^{1,\dagger}$, 
  \textbf{Qichun Liu}$^{1}$, 
  \textbf{Huanying Sun}$^{1}$,
  \textbf{Yuqing Wang}$^{1}$,
  \textbf{Shuaipeng Wang}$^{1}$,\\
  \textbf{Tiefu Li}$^{4,*}$, and
  \textbf{Yulong Liu}$^{1,\S}$\\[0.8em]
  \small $^{1}$Beijing Key Laboratory of Fault-Tolerant Quantum Computing, Beijing Academy of Quantum Information Sciences, Beijing 100193, China\\
  \small $^{2}$Beijing National Laboratory for Condensed Matter Physics, Institute of Physics, Chinese Academy of Sciences, Beijing 100190, China\\
  \small $^{3}$University of Chinese Academy of Sciences, Beijing 100049, China\\
  \small $^{4}$School of Integrated Circuits, BNRist and Frontier Science Center for Quantum Information, Tsinghua University, Beijing 100084, China\\[0.5em]
}

\date{\today}	

\abstract{While phononic bandgap engineering unlocks unprecedented quality factors in mechanical resonators, scaling these delicate structures to the wafer level with high yield and integrating them into cavity-optomechanical devices via advanced packaging remain major bottlenecks. Here, we report a wafer-scale fabrication method for soft-clamped phononic crystal (PnC) membranes that achieves a 100\% batch-release success rate across a 4-inch wafer. We further develop an indium-bump flip-chip bonding process to package these silicon nitride membranes with superconducting microwave cavities, forming integrated cavity-optomechanical devices with ultralow microwave dissipation that operate deep within the resolved-sideband regime ($\Omega_m/\kappa > 78$). Using sideband pumping, we cool the localized defect mode into its quantum ground state with a minimum phonon occupancy of 0.58, setting a state-of-the-art benchmark for integrated PnC electromechanical systems. This work resolves critical manufacturing and packaging challenges for high-coherence mechanical resonators, paving a scalable route toward high-performance microwave optomechanical quantum interfaces.}
\maketitle
\section{Introduction}\label{sec:intro}
Highly stressed membranes, such as square silicon nitride (SiN) membranes, have provided a versatile platform for low-loss mechanical resonators and cavity optomechanics\cite{R7,R35,R40}. Building on this high tensile stress, trampoline resonators\cite{R36,R8}, soft-clamped PnC membranes\cite{R2,R3,R42} and membranes with hierarchical tethers\cite{R37} have further expanded the scope for suppressing mechanical dissipation through geometry engineering\cite{R32}. By reducing bending near the supports and increasing the fraction of elastic energy stored in tension, these designs enhance dissipation dilution\cite{R4,R5,R41,R43}, with PnC membranes\cite{R2,R3} reaching room-temperature quality factors above $10^8$. Translating these improvements into high-yield fabrication remains challenging\cite{R49}. Although wafer-scale batch fabrication has been demonstrated, fragile suspended structures are susceptible to rupture during wet release and subsequent handling, and faster etching can compromise device yield\cite{R36,R17}. Reliable release and chip separation that preserve membrane integrity are therefore essential for efficient, scalable production of high-$Q$ membrane resonators.

Microwave cavity optomechanical devices exploit radiation-pressure coupling between membrane motion and superconducting resonators to manipulate microwave photons and phonons\cite{R9,R10,R24,R46}. Low mechanical dissipation and compatibility with both optical and microwave fields make membrane resonators attractive interfaces for hybrid quantum systems\cite{R13,R15,R48}. Ground-state cooling of membrane motion{\mbox{\cite{R9,R38,R10,R44,R45}}} provides a basis for macroscopic quantum-state control. Membrane-based devices have also enabled long-lived coherent storage of microwave states{\mbox{\cite{R11}}}, intermode state swapping{\mbox{\cite{R12,R39}}}, and bidirectional microwave-to-optical conversion{\mbox{\cite{R13,R14,R15,R47}}}. Realizing these functions requires reproducible integration of a fragile membrane with a microwave circuit. In flip-chip architectures, the membrane--electrode separation determines the capacitive coupling and must be controlled together with chip alignment and parallelism\cite{R10,R15}. However, maintaining precise capacitor gaps remains a common challenge in adhesive bonding{\mbox{\cite{R46,R15,R11,R12,R51,R53}}}, as evidenced by reported deviations between nominal and actual gaps in spacer-defined, epoxy-bonded flip-chip devices, partly attributed to epoxy contraction during thermal cycling. These alignment and bonding requirements can limit assembly throughput and device-to-device reproducibility, motivating an efficient packaging process that provides reproducible gap control while preserving membrane integrity and low microwave loss\cite{R50}.

To address these bottlenecks, we report the wafer-scale fabrication, flip-chip integration, and ground-state cooling of soft-clamped PnC silicon nitride membrane resonators. Specifically, combining auxiliary release holes with deep reactive-ion etching (DRIE) and KOH wet etching enables batch fabrication on a 4-inch wafer with a 100\% yield. We also develop a microwave superconducting-circuit compatible bump-bonding packaging scheme using indium (In) pillars in deep-etched silicon recesses on the microwave chip, achieving submicrometre gap control while preserving low microwave cavity dissipation. Together, enhanced single-photon coupling and a narrow cavity linewidth (\mbox{$\kappa$} less than {\mbox{20 kHz}}) place the integrated device deep within the resolved-sideband regime ({\mbox{$\Omega_{\mathrm m}/\kappa > 78$}}). In a dilution refrigerator, microwave sideband pumping cools the mechanical defect mode into its quantum ground state with a mean phonon occupation of {\mbox{$0.58\pm0.04$}}, setting a state-of-the-art benchmark for integrated PnC electromechanical systems. Fundamentally, this platform establishes an ultrastable microwave optomechanical interface that supports macroscopic quantum state preparation, manipulation, storage, and transduction.

\begin{figure*}[!tp]
\centering
\includegraphics[width=\textwidth]{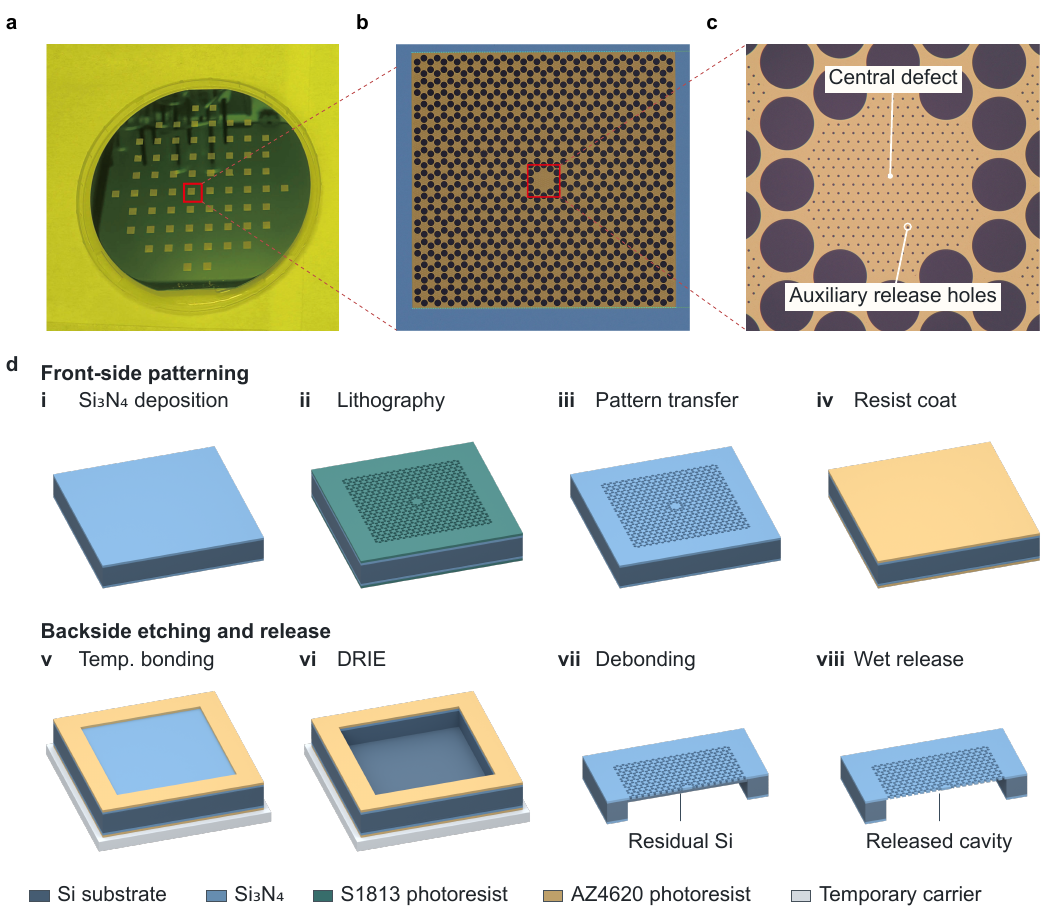}
\caption{\textbf{Structure and wafer-scale fabrication of SiN PnC mechanical resonators.} \textbf{a}, Photograph of the full wafer and resonator array. \textbf{b}, Periodic PnC hole array on the device surface. \textbf{c}, Optical micrograph of the central defect region and auxiliary release holes. \textbf{d}, Fabrication sequence comprising membrane patterning, temporary bonding, backside etching and wet release.}\label{fig:one}
\end{figure*}

\section[Results]{Results}\label{sec:results}
\subsection{High-yield fabrication of SiN PnC mechanical resonators}\label{sec:fabrication}
The wafer-scale mechanical resonators are fabricated on a 4-inch, double-side-polished, high-resistivity silicon wafer. A SiN film approximately 100 nm thick with a tensile stress of 1.2 GPa is grown by low-pressure chemical vapour deposition (LPCVD). The silicon wafer is 500 {\mbox{$\mu$}}m thick. The SiN resonators have an array pitch of 8.5 mm, and each membrane-resonator region measures {\mbox{$3.2\times3.2$}} mm{\mbox{$^2$}}. The SiN mechanical resonators follow a honeycomb design{\mbox{\cite{R2}}} with a period of 160 {\mbox{$\mu$}}m. The mechanical resonators fabricated in this work are shown in Fig.~{\mbox{\ref{fig:one}}}. The full wafer contains 66 complete mechanical resonators (Fig.~{\mbox{\ref{fig:one}}}a). Each resonator consists of a 100-nm-thick SiN membrane with soft clamping (Fig.~{\mbox{\ref{fig:one}}}b) and a circular central defect region, approximately {\mbox{$220\times220~\mu\mathrm{m}^2$}} in size (Fig.~{\mbox{\ref{fig:one}}}c). To ensure efficient batch fabrication, holes with a diameter of 3 {\mbox{$\mu$}}m are introduced at the defect centre and selected surrounding positions. These holes reduce residual silicon during KOH etching and improve the release success rate. Microscopic inspection confirms that all 66 resonators on the measured wafer remain intact after release, corresponding to a release yield of 100\%.

\begin{figure*}[!tp]
\centering
\includegraphics[width=.90\textwidth,height=.80\textheight,keepaspectratio]{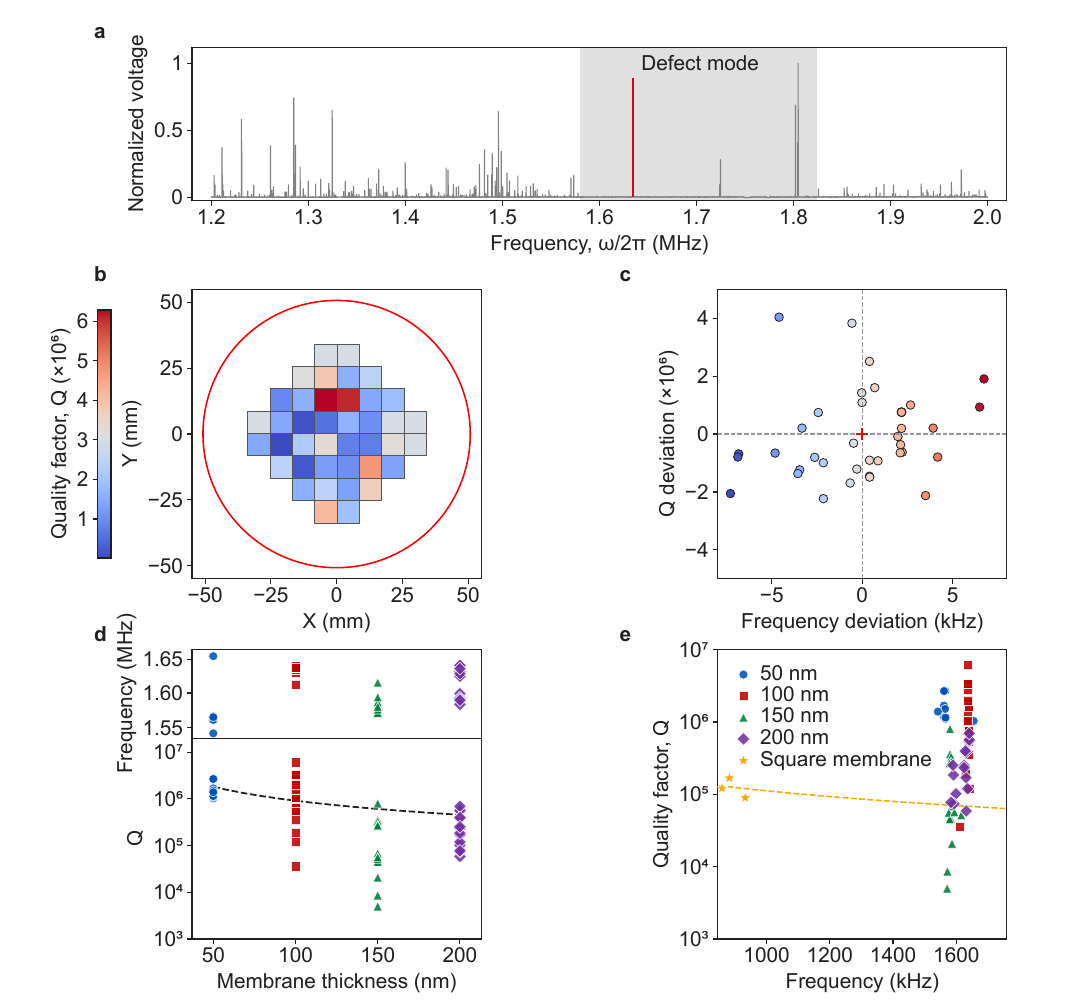}
\caption{\textbf{Mechanical response and wafer-scale characterization of SiN PnC mechanical resonators.} \textbf{a}, Broadband mechanical-response spectrum and the defect mode within the bandgap. \textbf{b}, Spatial distribution of resonator {\mbox{$Q$}} factors across the wafer. \textbf{c}, Statistical distribution of mechanical-frequency and {\mbox{$Q$}}-factor deviations. \textbf{d}, Mechanical frequency (top) and {\mbox{$Q$}} factor (bottom) for devices with different membrane thicknesses. \textbf{e}, Frequency--{\mbox{$Q$}} distributions of PnC devices with different membrane thicknesses and square-membrane controls.\label{fig:two}}
\end{figure*}

The detailed fabrication process is shown in Fig.~{\mbox{\ref{fig:one}}}d. The membrane pattern is defined using a mask aligner (MA-6). After the designed resonator pattern is transferred to photoresist, reactive-ion etching (RIE) of the front-side SiN film forms the final resonator pattern. Photoresist is then applied to protect the front-side SiN layer, and its adhesion is used to bond the wafer to a temporary carrier wafer, protecting the front side during DRIE. Following exposure of the backside release regions, RIE removes the backside SiN layer, and DRIE etches the exposed Si substrate. The wafer is removed for the next process step when approximately 50 {\mbox{$\mu$}}m of Si remains. KOH is then used to etch the residual Si beneath the SiN membrane. The wafer is held vertically in a 20\% aqueous KOH solution to complete membrane release. The released membranes are extremely fragile. The wafer is carefully cleaned in a 10\% hydrochloric acid bath, rinsed in deionized water to remove the residual solution and then transferred through ethanol. A nitrogen gun is used to gently blow-dry the ethanol from the membrane surfaces.

We first characterized the room-temperature mechanical response using laser Doppler vibrometry. Figure~{\mbox{\ref{fig:two}}}a presents the broadband spectrum, with the phononic bandgap indicated by grey shading and the localized defect mode marked in red. We then examined the spatial variation of resonance frequency and quality factor across the wafer, followed by comparisons among different membrane thicknesses and geometries.

Figure~{\mbox{\ref{fig:two}}}b maps the mechanical quality factors of the 40 centrally located resonators characterized on the 4-inch wafer. All 66 resonators remained intact after release; however, limitations of the sample stage prevented measurements of the peripheral devices. The mechanical-performance statistics therefore refer to the 40 measured central devices, whereas the release yield is based on all 66 resonators. For this measured subset of 100-nm-thick membranes, the mean quality factor is {\mbox{$2.24\times10^6$}}, with values typically of order {\mbox{$10^6$}}. Figure~{\mbox{\ref{fig:two}}}c shows the corresponding frequency and quality-factor deviations. Most frequency deviations lie within {\mbox{$\pm5$}} kHz. These variations can include both fabrication differences and measurement uncertainty, and characterize mechanical performance separately from the structural release yield.

Figure~{\mbox{\ref{fig:two}}}d shows the measured resonance frequencies and quality factors for membranes with thicknesses from 50 to 200 nm. Their resonance frequencies lie near 1.55--1.65 MHz, and the measured quality factors exhibit substantial device-to-device variation. Finally, Fig.~{\mbox{\ref{fig:two}}}e compares the frequency--{\mbox{$Q$}} distributions of these PnC devices with those of square-membrane controls. Many of the 50- and 100-nm PnC devices combine megahertz frequencies with {\mbox{$Q>10^6$}}, and the highest measured quality factors approach {\mbox{$10^7$}}. These highest values should be distinguished from the wafer-average value for the 100-nm sample. The corresponding frequency--quality-factor products are of order {\mbox{$10^{12}$}} Hz and approach {\mbox{$10^{13}$}} Hz for the highest-{\mbox{$Q$}} devices.

Together, these results demonstrate the intact release of all 66 devices on the measured 4-inch wafer. Room-temperature characterization of the 40 accessible central devices yields mechanical quality factors typically of order {\mbox{$10^6$}}, while the best devices in the thickness-dependent measurements approach {\mbox{$10^7$}}. The process combines high release yield with wafer-scale fabrication of soft-clamped PnC membranes, providing a practical basis for producing devices for subsequent integration.

\subsection{Flip-chip bonding of PnC membranes to a microwave resonator}\label{sec:bonding}

\begin{figure*}[!tp]
\centering
\includegraphics[width=.90\textwidth,height=.80\textheight,keepaspectratio]{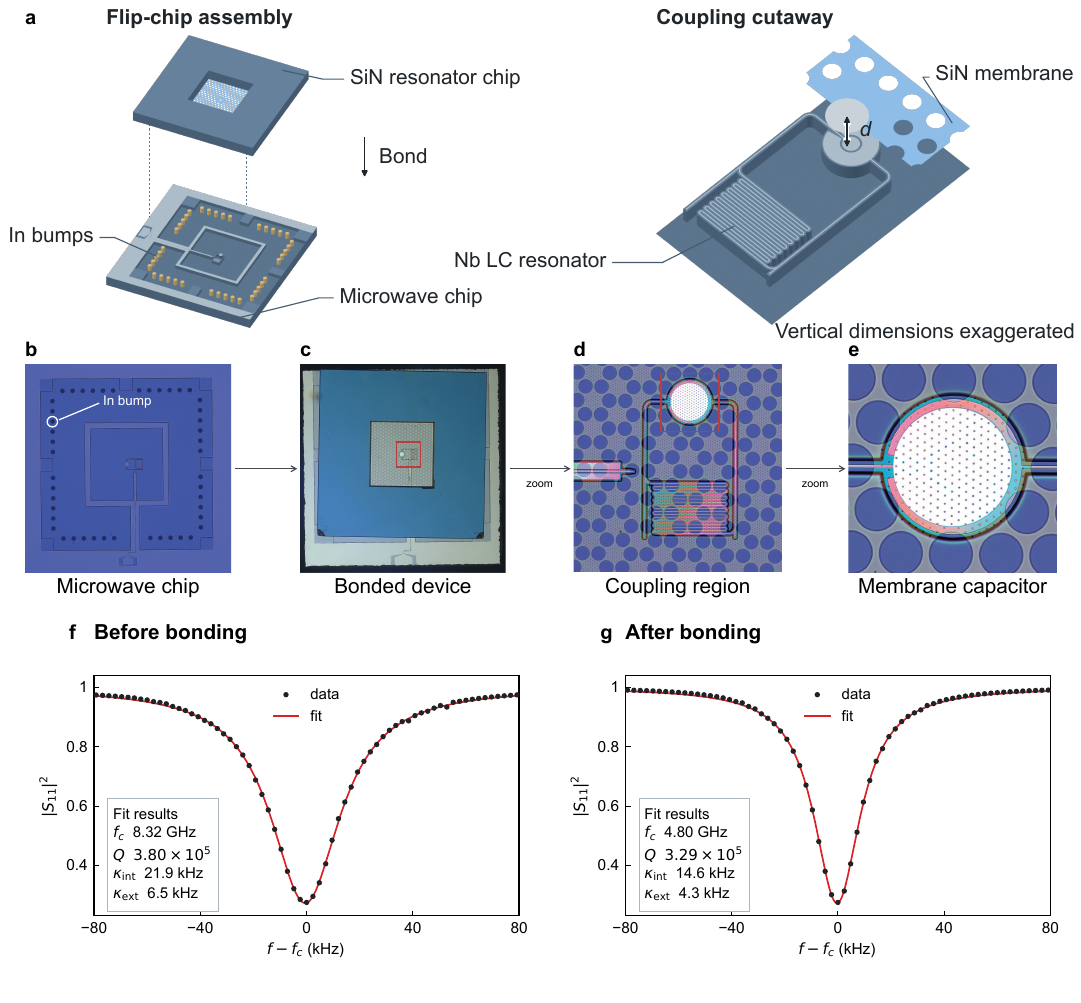}
\caption{\textbf{Flip-chip bonding of a PnC mechanical resonator to a microwave cavity and characterization of the cavity response.} \textbf{a}, Schematic of the flip-chip assembly of the resonator and microwave chips, with a cutaway view of the local coupling structure. The gap {\mbox{$d$}} is marked by a vertical double-headed arrow in the upper-right cutaway. \textbf{b}, Microwave chip before bonding. \textbf{c}, Assembled device after bonding. \textbf{d}, Optical micrograph of the central coupling region. \textbf{e}, Magnified view of the membrane defect region and electrode. \textbf{f,g}, Microwave power reflectance {\mbox{$|S_{11}|^2$}} before and after bonding. Black points are measurements and red curves are fits.\label{fig:three}}
\end{figure*}

Indium interconnects and thermocompression bonding have been used in multilayer superconducting quantum circuits\cite{R18,R19,R20}. Polymer spacers can improve control of chip separation and parallelism\cite{R21}, while asymmetric indium structures and bonding under compression at multiple angles reduce bonding tilt\cite{R22}. These approaches provide a foundation for low-loss assembly of superconducting chips, but fragile suspended membranes additionally require protection during release and control of the local coupling gap. Microwave optomechanical devices require coupling between a mechanical resonator and a superconducting microwave circuit. The separation between the mechanical membrane and microwave circuit determines a key device parameter: the optomechanical coupling strength. Efficient assembly of the membrane-resonator chip and microwave-circuit chip is challenging because the mechanical membrane is fragile. Conventionally, the mechanical resonator and microwave-circuit chip are bonded with epoxy under a microscope using a manual translation stage. This method often leads to poorly controlled coupling strength in the assembled device and a risk of membrane rupture during bonding. We use In-bump packaging, which is widely employed in semiconductor processing, to secure the chips, and incorporate an interchip spacing into the microwave-circuit chip to control the optomechanical coupling strength. To ensure control of the bonding gap, In pillars are formed in deep-etched silicon recesses in the microwave-circuit chip. After bonding, the gap is set jointly by the etch depth and the geometry of the contacting surfaces. Figure~\ref{fig:three}a shows the flip-chip assembly of the SiN membrane resonator and microwave chip, together with the local coupling structure. In the upper-right cutaway of Fig.~{\mbox{\ref{fig:three}}}a, the vertical double-headed arrow labelled {\mbox{$d$}} denotes the membrane--electrode gap; the vertical dimensions are schematic. Figures~\ref{fig:three}b and \ref{fig:three}c show the microwave chip before bonding and the assembled device after bonding, respectively.

The mechanical resonator and its metallized layer are integrated into the microwave cavity to form a mechanically variable shunt capacitance, {\mbox{$C_{\mathrm m}(x)$}}. Figure~{\mbox{\ref{fig:three}}}d and its magnified view in Fig.~{\mbox{\ref{fig:three}}}e show the central region of this mechanical capacitor, whose two plates are the metallized membrane and the chip electrode. The membrane centre is metallized, making changes in the mechanical capacitance particularly sensitive to the out-of-plane displacement mode at the membrane centre. In Figs.~{\mbox{\ref{fig:three}}}f and {\mbox{\ref{fig:three}}}g, the black points are measurements and the red curves are fits. Fits to the power-reflection spectra, {\mbox{$|S_{11}|^2$}}, give resonance frequencies of 8.32 and 4.80 GHz and intrinsic quality factors of {\mbox{$3.80\times10^5$}} and {\mbox{$3.29\times10^5$}} before and after bonding, respectively. The frequency shift is consistent with capacitive loading by the metallized membrane, while the intrinsic quality factor remains of the same order after integration.

The bonded device is mounted on a vibration isolator in a dilution refrigerator. For the device in Fig.~{\mbox{\ref{fig:three}}}g, microwave reflection measurements using a vector network analyser yield an intrinsic linewidth of {\mbox{$\kappa_{\mathrm i}/(2\pi)=14.6$}} kHz and an external coupling linewidth of {\mbox{$\kappa_{\mathrm e}/(2\pi)=4.3$}} kHz. These give a total linewidth of {\mbox{$\kappa/(2\pi)=18.9$}} kHz and an outcoupling efficiency of {\mbox{$\eta=\kappa_{\mathrm e}/\kappa\simeq0.228$}}. The low-temperature defect-mode frequency is {\mbox{$\Omega_{\mathrm m}/(2\pi)=1.48$}} MHz, satisfying the resolved-sideband condition {\mbox{$\kappa\ll\Omega_{\mathrm m}$}}. Reducing microwave resonator dissipation remains a key bottleneck for high-cooperativity electromechanical platforms. Notably, our indium-bump flip-chip packaging further lowers the cavity internal dissipation rate. Calibration from the temperature dependence of the mechanical-sideband area under weak driving{\mbox{\cite{R10}}}, together with frequency-noise calibration{\mbox{\cite{R23}}}, yields a single-photon coupling rate of {\mbox{$g_0/(2\pi)=0.73$}} Hz. Details of the microwave wiring, pump cancellation and amplified readout are provided in Supplementary Fig.~S5. The recessed indium-bump architecture therefore combines mechanical attachment with geometrical control of the coupling gap, while preserving a low-loss microwave response suitable for resolved-sideband cooling.

\subsection[Ground-state cooling of the mechanical defect mode]{Ground-state cooling of the mechanical defect mode}\label{sec:cooling}

Out-of-plane membrane displacement changes the membrane--electrode capacitance and thus modulates the cavity resonance frequency, $\omega_{\mathrm c}(x)\simeq\omega_{\mathrm c}(0)+G_xx$. The dispersive interaction before linearization is $H_{\mathrm{int}}/\hbar=g_0a^\dagger a(b+b^\dagger)$, where $a$ and $b$ are the annihilation operators for cavity photons and mechanical phonons, respectively. The physical displacement is $x=x_{\mathrm{zpf}}(b+b^\dagger)$, with $g_0=G_xx_{\mathrm{zpf}}$ and $G_x=\partial\omega_{\mathrm c}/\partial x$. Under strong pumping, writing $a=\alpha+d$ and defining $n_{\mathrm c}=|\alpha|^2$ and $G=g_0\sqrt{n_{\mathrm c}}$, and neglecting higher-order fluctuations, gives $H_{\mathrm{lin}}/\hbar=G(d^\dagger+d)(b+b^\dagger)$. Under red-sideband pumping and the rotating-wave approximation, the interaction becomes $H_{\mathrm{BS}}/\hbar\simeq G(d^\dagger b+db^\dagger)$, describing exchange between cavity fluctuations and mechanical phonons\cite{R24,R25}.

Ground-state cooling uses a red-detuned pump, $\Delta=\omega_{\mathrm p}-\omega_{\mathrm c}\simeq-\Omega_{\mathrm m}$, to enhance anti-Stokes scattering and extract phonons from the mechanical mode\cite{R9,R10}. In the weak-coupling approximation, the anti-Stokes and Stokes scattering rates are, respectively,
\begin{equation}
\begin{gathered}
A_-=\frac{G^2\kappa}{(\kappa/2)^2+(\Delta+\Omega_{\mathrm m})^2},\\[3pt]
A_+=\frac{G^2\kappa}{(\kappa/2)^2+(\Delta-\Omega_{\mathrm m})^2}.
\end{gathered}
\label{eq:scattering}
\end{equation}
The net optomechanical damping is\cite{R26,R27}

\begin{equation}
 \Gamma_{\mathrm{opt}}=A_--A_+\simeq\frac{4G^2}{\kappa}=\frac{4g_0^2n_{\mathrm c}}{\kappa}.
\label{eq:damping}
\end{equation}

The approximation in Eq.~\eqref{eq:damping} applies for $\Delta\simeq-\Omega_{\mathrm m}$, $\kappa\ll\Omega_{\mathrm m}$, $G\ll\kappa$ and $\Gamma_{\mathrm{tot}}\ll\kappa$. Here, $\kappa=\kappa_{\mathrm i}+\kappa_{\mathrm e}$ is the total cavity energy-decay rate, $\Gamma_{\mathrm m}$ is the intrinsic mechanical energy-decay rate, and $\Gamma_{\mathrm{tot}}=\Gamma_{\mathrm m}+\Gamma_{\mathrm{opt}}$. Linewidths reported in hertz are $\kappa/(2\pi)$ and $\Gamma/(2\pi)$, respectively. Under these conditions, the output microwave power spectrum, normalized to noise quanta, can be described near the cavity resonance by an input--output model that includes noise correlations\cite{R10}:
\begin{equation}
\begin{aligned}
& S_{\mathrm{out}}(\nu)
  = n_{\mathrm{bg}}
  + \frac{\eta\,\Gamma_{\mathrm m}\Gamma_{\mathrm{opt}}}
         {(\nu-\Omega_{\mathrm{eff}})^2+\Gamma_{\mathrm{tot}}^2/4}
\\
&\; {}\times \left[
  n_{\mathrm m}^{\mathrm{th}}
  - \left(2+\frac{\Gamma_{\mathrm{opt}}}{\Gamma_{\mathrm m}}\right)
    n_{\mathrm c}^{\mathrm{th}}
  + \left(1+\frac{\Gamma_{\mathrm{opt}}}{\Gamma_{\mathrm m}}\right)
    n_{\mathrm{in}}
  \right].
\end{aligned}
\label{eq:noise}
\end{equation}
Here, $\nu=\omega-\omega_{\mathrm p}$, $\Omega_{\mathrm{eff}}$ is the mechanical frequency including the optical-spring shift, $n_{\mathrm{bg}}=n_{\mathrm{add}}+4\eta(n_{\mathrm c}^{\mathrm{th}}+1/2)$, and $n_{\mathrm{add}}$ is the added noise under this spectral normalization convention. The mechanical-bath occupation is $n_{\mathrm m}^{\mathrm{th}}$, and $n_{\mathrm c}^{\mathrm{th}}=\eta n_{\mathrm{in}}+(1-\eta)n_{\mathrm{int}}$ is the effective cavity-noise-bath occupation. Here, $n_{\mathrm{in}}$ and $n_{\mathrm{int}}$ describe input and internal noise, respectively, and are distinct from the coherent pump photon number $n_{\mathrm c}$. The Lorentzian term in Eq.~\eqref{eq:noise} includes cross-correlations between the noise and the mechanical response, which can produce noise squashing. The mechanical feature and adjacent background should therefore be fitted jointly, and the occupations of both baths extracted using the same gain and spectral normalization\cite{R10,R15}. Including finite Stokes scattering, the steady-state mean phonon number is\cite{R24,R26,R27}

\begin{equation}
\begin{split}
n_{\mathrm m}&=\frac{\Gamma_{\mathrm m}n_{\mathrm m}^{\mathrm{th}}+A_++(A_-+A_+)n_{\mathrm c}^{\mathrm{th}}}{\Gamma_{\mathrm m}+A_--A_+}\\
&\simeq\frac{\Gamma_{\mathrm m}}{\Gamma_{\mathrm{tot}}}n_{\mathrm m}^{\mathrm{th}}+
\frac{\Gamma_{\mathrm{opt}}}{\Gamma_{\mathrm{tot}}}n_{\mathrm c}^{\mathrm{th}}.
\end{split}\label{eq:occupation}
\end{equation}

\begin{figure*}[!tp]
\centering
\includegraphics[width=.90\textwidth,height=.80\textheight,keepaspectratio]{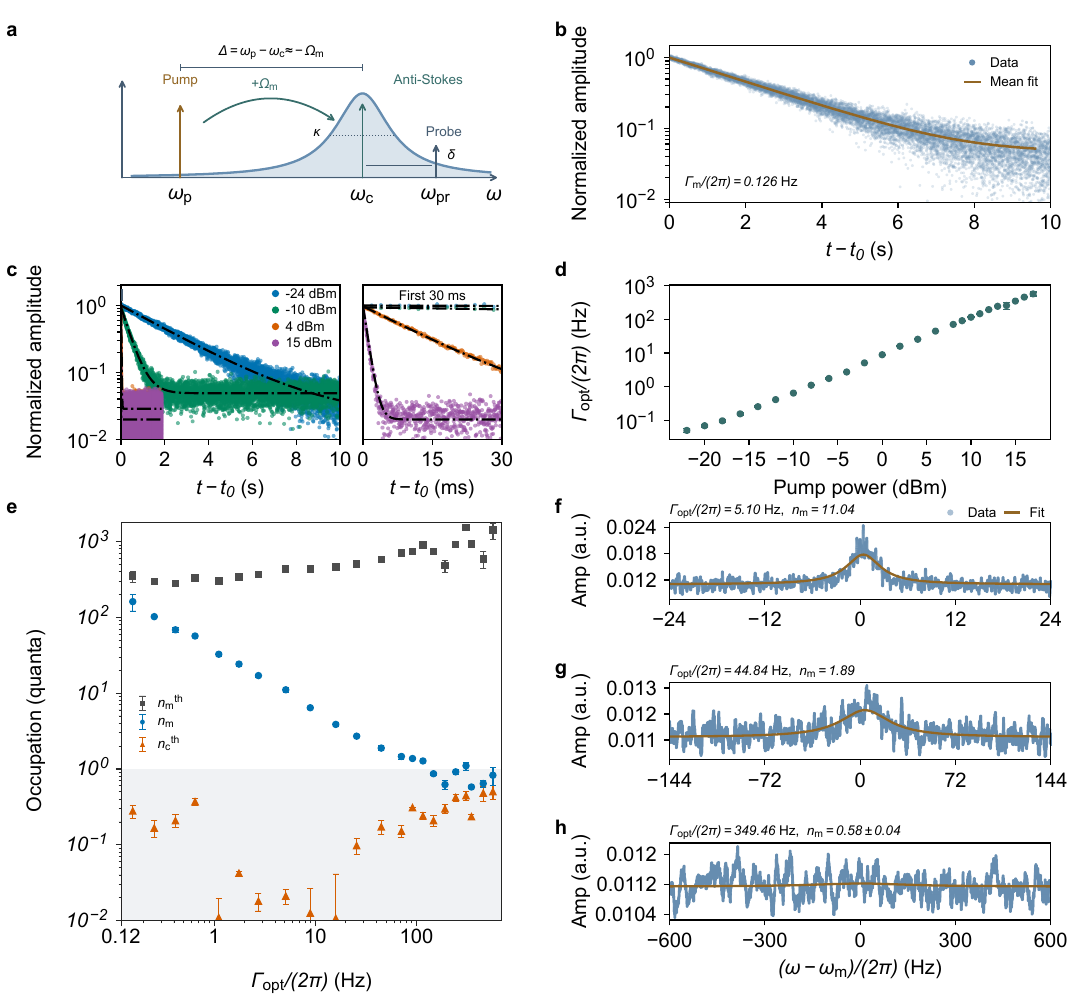}
\caption{\textbf{Mechanical linewidth and sideband cooling of the mechanical mode.} \textbf{a}, Frequency-domain schematic of cavity-optomechanical sideband cooling. \textbf{b}, Cryogenic mechanical ringdowns at a source-power setting of {\mbox{$-24$}} dBm. Blue points are two normalized amplitude records; the single red curve is the mean of their fitted amplitude envelopes. Their mean energy-decay linewidth gives a weak-drive estimate of the intrinsic linewidth, {\mbox{$\Gamma_{\mathrm m}/(2\pi)\simeq0.126$}} Hz, assuming negligible residual optomechanical damping. \textbf{c}, Mechanical ringdowns at different pump powers. \textbf{d}, Optomechanical damping versus pump power. \textbf{e}, Occupations of the mechanical mode and the two baths as functions of optomechanical damping. \textbf{f--h}, Mechanical spectra and fits at representative operating points. Panel h shows the 15-dBm pump-power setting, with {\mbox{$\Gamma_{\mathrm{opt}}/(2\pi)=334.09$}} Hz and {\mbox{$n_{\mathrm m}=0.58\pm0.04$}}. The damping rates plotted in hertz denote {\mbox{$\Gamma_{\mathrm{opt}}/(2\pi)$}}.}\label{fig:four}
\end{figure*}
The approximate expression in Eq.~\eqref{eq:occupation} neglects the quantum-backaction correction arising from finite sideband resolution. Ground-state cooling requires $n_{\mathrm m}<1$ but does not require the initial mechanical-bath occupation $n_{\mathrm m}^{\mathrm{th}}$ to be below one. The key is a cooling rate sufficient to overcome thermalization characterized by $\Gamma_{\mathrm m}n_{\mathrm m}^{\mathrm{th}}$, together with suppression of effective cavity noise. For an ideal cold cavity and red-sideband pumping{\mbox{\cite{R28}}, the residual Stokes process gives {\mbox{$n_{\mathrm{BA}}\simeq[\kappa/(4\Omega_{\mathrm m})]^2\simeq1.02\times10^{-5}$}}}. Increasing the pump broadens the mechanical linewidth, but the output spectral-peak area also varies with measurement gain and noise correlations. Ground-state cooling therefore cannot be established solely from the linewidth or an uncorrected peak area. Microwave phase noise, cavity-frequency noise and drive-induced bath heating can all limit cooling{\mbox{\cite{R10,R29}}}. Here, the mechanical occupation is inferred from thermal calibration and the noise-correlation model in Eqs.~{\mbox{\eqref{eq:noise}}} and {\mbox{\eqref{eq:occupation}}}. The integrated mechanical-sideband power versus sample-holder temperature and its linear calibration are presented in Supplementary Fig.~S2.

Figure~\ref{fig:four}a illustrates anti-Stokes cooling driven by a red-detuned pump. The grey-blue curve represents the cavity response, and the red arrow represents the pump, with $\Delta=\omega_{\mathrm p}-\omega_{\mathrm c}\simeq-\Omega_{\mathrm m}$. A pump photon absorbs a mechanical phonon and is scattered towards the cavity resonance (green arrow), reducing the mechanical occupation. The purple arrow denotes a weak probe, $\delta=\omega_{\mathrm{pr}}-\omega_{\mathrm c}$ is the probe detuning from the cavity resonance, and $\kappa$ denotes the cavity linewidth. Figure~{\mbox{\ref{fig:four}}}b shows the low-power ringdowns at a {\mbox{$-24$}} dBm source setting. Take this lowest-power result as a cryogenic intrinsic-linewidth estimate, {\mbox{$\Gamma_{\mathrm m}/(2\pi)\simeq0.126$}} Hz, under the assumption that residual optomechanical damping is negligible. Figure~\ref{fig:four}c shows mechanical ringdowns at different pump powers, and Fig.~\ref{fig:four}d shows the optomechanical damping extracted from these ringdowns. 

Figure~\ref{fig:four}e summarizes the occupations of the mechanical mode and the two effective baths as functions of optomechanical damping. Whereas prior studies frequently report substantial pump-induced heating, a major advance of our packaging approach is that optimizing the spatial distribution of the indium interconnects and confining the electric field predominantly within the vacuum gap suppresses two-level system (TLS) defect losses. Consequently, Figure~\ref{fig:four}e shows no pronounced cavity heating across the tested pump powers, keeping both the cavity thermal noise and the thermal phonon occupation below unity even at high microwave drive powers and outperforming prior packaged electromechanical implementations.

Figures~\ref{fig:four}f--h show representative output microwave noise spectra in order of increasing optomechanical damping, with blue points for data and red curves for fits. For $\Gamma_{\mathrm{opt}}/(2\pi)$ values of 5.10, 44.84, and 334.09 Hz, the corresponding mechanical occupations are 11.03, 1.89, and {\mbox{$0.58\pm0.04$}}, respectively. Figure~{\mbox{\ref{fig:four}}}h presents the spectrum at a pump-power setting of 15 dBm, corresponding to the operating point marked by the red circle in Fig.~{\mbox{\ref{fig:four}}}e. Under the current calibration and spectral-fitting convention, the minimum mean mechanical phonon number reaches {\mbox{$0.58\pm0.04$}}, satisfying the ground-state-cooling criterion $n_{\mathrm m}<1$.

The minimum mean phonon occupation of {\mbox{$n_{\mathrm m}=0.58\pm0.04$}} demonstrates ground-state cooling in a device produced using the fabrication and indium-bonding processes developed here. This result connects the fabrication and packaging advances to quantum-regime operation, establishing the suitability of the integrated membrane--microwave platform for quantum optomechanical experiments. Table~{\mbox{\ref{tab:cooling}}} compares membrane resonators by packaging, mechanical quality factor, total microwave cavity linewidth and minimum mean phonon occupation after cooling.

\begin{table}[!ht]
\centering
\caption{\textbf{Mechanical quality factor, microwave cavity linewidth and cooled phonon occupation of membrane resonators.}}\label{tab:cooling}
\footnotesize
\setlength{\tabcolsep}{2pt}
\renewcommand{\arraystretch}{1.13}
\begin{tabular*}{\columnwidth}{@{}>{\raggedright\arraybackslash}p{.425\columnwidth}@{\extracolsep{\fill}}ccc@{}}
\toprule
\shortstack[l]{Resonator\\(packaging, cavity type)} & \shortstack{Mechanical\\$Q_{\mathrm m}$} &
  \shortstack{Linewidth\\$\kappa/(2\pi)$ (kHz)} &
  \shortstack{Min. occupation\\$n_{\mathrm{m,min}}$} \\
\midrule
SiN membrane\newline (\mbox{epoxy-bonded}, \mbox{3D-cavity})\cite{R46}
  & $3.5\times10^7$ & 45.5 & $5.2\pm0.7$ \\
\specialrule{0.28pt}{1.1pt}{1.1pt}
SiN PnC membrane\newline (\mbox{epoxy-bonded}, \mbox{planar LC cavity})\cite{R10}
  & $1.5\times10^9$ & 240 & $0.76\pm0.16$ \\
\specialrule{0.28pt}{1.1pt}{1.1pt}
SiN membrane\newline (\mbox{epoxy-bonded}, \mbox{3D-cavity})\cite{R51}
  & $8.0\times10^7$ & 301 & $\simeq 0.3$ \\
\specialrule{0.28pt}{1.1pt}{1.1pt}
SiN membrane\newline (\mbox{epoxy-bonded}, \mbox{planar LC cavity})\cite{R15}
  & $1.28\times10^7$ & 1640--2310 & 0.34 \\
\specialrule{0.28pt}{1.1pt}{1.1pt}
SiN membrane\newline (\mbox{epoxy-bonded}, \mbox{planar LC cavity})\cite{R11}
  & $7.2\times10^7$ & 208.2 & 0.78 \\
\specialrule{0.28pt}{1.1pt}{1.1pt}
SiN membrane\newline (\mbox{epoxy-bonded}, \mbox{3D-cavity})\cite{R53}
  & $7.9\times10^7$ & 1500 & $1.6\pm0.4$ \\
\specialrule{0.28pt}{1.1pt}{1.1pt}
3C-SiC membrane\newline (\mbox{epoxy-bonded}, \mbox{3D-cavity})\cite{R12}
  & $1.18\times10^8$ & 160 & $0.90\pm0.03$ \\
\midrule
\textbf{This work}\newline SiN PnC membrane\newline (\mbox{indium-bonded}, \mbox{planar LC cavity})
  & $1.17\times10^7$ & \textbf{18.9} & \textbf{0.58\,$\pm$\,0.04} \\
\bottomrule
\end{tabular*}
\end{table}
\section{Discussion}\label{sec:discussion}

The release holes provide etchant access, but their size and placement also affect how stress is distributed around the defect. Incorporating these holes into the PnC design would allow us to tailor the stress distribution{\mbox{\cite{R43}}} while preserving etchant access and the soft clamping of the defect mode. At a given tensile stress and mode shape, thinning the membrane reduces the fraction of vibrational energy stored in bending and enhances dissipation dilution{\mbox{\cite{R4}}}. At a fixed lattice period, the mechanical {\mbox{$Q$}} of soft-clamped defect modes is approximately inversely proportional to membrane thickness when surface loss dominates{\mbox{\cite{R2}}}. These results motivate reducing the SiN thickness in our design to {\mbox{10 nm}}. Together, these changes could bring the mechanical {\mbox{$Q$}} into the {\mbox{$10^8-10^9$}} range.

Using our superconducting-compatible bump-bonding packaging approach, recessed indium bumps join the membrane and microwave chips, with the recess depth and contact geometry precisely setting the interchip gap. This spacing determines how strongly mechanical motion modulates the capacitance and shifts the microwave resonance frequency. Notably, the bonded cavity retains an ultralow total linewidth of {\mbox{18.9 kHz}}, far below the {\mbox{1.48 MHz}} defect-mode frequency, allowing the integrated device to operate deep within the resolved-sideband regime ({\mbox{$\Omega_{\mathrm m}/\kappa > 78$}}). This deep sideband resolution strongly suppresses Stokes heating and favors anti-Stokes phonon extraction under red-sideband pumping. Furthermore, incorporating packaging materials with higher millikelvin thermal conductivity could improve heat dissipation from the bonded stack to the cold stage and suppress parasitic pump-induced heating.

Finally, achieving a calibrated mean phonon occupancy of {\mbox{$n_{\mathrm m}=0.58\pm0.04$}} demonstrates quantum-regime operation of the integrated device. Since this value remains well above the ideal resolved-sideband backaction limit, further reductions in phonon occupancy should be accessible through suppressed cavity noise and enhanced cryogenic thermalization. Together, high-yield wafer-scale release, low-loss packaging integration, and sub-phonon occupation provide a scalable platform for developing multimode quantum memories and microwave-to-optical interfaces. Advancing toward these applications will also require systematic characterization of coherence lifetimes, multimode coupling, as well as optical loss and absorption heating in transduction architectures.

\bibliography{references}
\section*{Acknowledgements}
The authors acknowledge the support of the National Natural Science Foundation of China (No.~92365210, No.~12374325, No.~12574547 and No.~12304387), Beijing Natural Science Foundation (Z240007), National Key Research and Development Program of China (Grant No.~2022YFA1405200), and Beijing Academy of Quantum Information Sciences (Grant No.~Y26NG262907).
\par\vspace{4pt}
\section*{Author contributions}
Y.~C. and W.~W. designed and fabricated the devices and performed the measurements, with assistance from Q.~L., H.~S. and T.~L. Y.~L. conceived the original idea, supervised the research and co-wrote the manuscript with Y.~C. All authors approved the final manuscript for publication.
\par\vspace{4pt}
\section*{Competing interest}
The authors declare no competing interests.

\end{document}


\pagestyle{headings}
\setcounter{secnumdepth}{0}
\renewcommand{\thefigure}{\arabic{figure}}
\renewcommand{\thetable}{\arabic{table}}
\renewcommand{\theequation}{\arabic{equation}}
\renewcommand{\figurename}{Supplementary Figure}
\renewcommand{\tablename}{Supplementary Table}
\renewcommand{\refname}{Supplementary References}
\renewcommand{\bibnumfmt}[1]{#1.}
\renewcommand{\bibsection}{\section*{Supplementary References}%
  \label{si:references}\pdfbookmark[1]{Supplementary References}{bm.references}}
\setcitestyle{super,comma,open={},close={}}
\hypersetup{hidelinks,pdfdisplaydoctitle=true,pdftitle={High-yield fabrication, stable packaging and ground-state cooling of phononic-crystal membrane resonators -- Supplementary Information},
  pdfauthor={Yanlin Chen, Wenyan Wang, Qichun Liu, Huanying Sun, Yuqing Wang, Shuaipeng Wang, Tiefu Li and Yulong Liu}}
\pdfbookmark[0]{Supplementary Information}{bm.cover}
\begin{center}
{\fontsize{16}{20}\selectfont\bfseries High-yield fabrication, stable packaging and ground-state cooling of phononic-crystal membrane resonators\par}
\vspace{8pt}
{\large Supplementary Information\par}
\vspace{7pt}
{\normalsize
Yanlin Chen$^{1,2,3,\dagger}$, Wenyan Wang$^{1,\dagger}$, Qichun Liu$^{1}$, Huanying Sun$^{1}$,
Yuqing Wang$^{1}$, Shuaipeng Wang$^{1}$,\\ Tiefu Li$^{4,*}$ and Yulong Liu$^{1,\S}$\par}
\end{center}
\begingroup
\small\raggedright\setlength{\parindent}{0pt}\setlength{\parskip}{2pt}
\hangindent=1.4em\hangafter=1\makebox[1.4em][l]{$^{1}$}Beijing Key Laboratory of Fault-Tolerant Quantum Computing, Beijing Academy of Quantum Information Sciences, Beijing 100193, China\par
\hangindent=1.4em\hangafter=1\makebox[1.4em][l]{$^{2}$}Beijing National Laboratory for Condensed Matter Physics, Institute of Physics, Chinese Academy of Sciences, Beijing 100190, China\par
\hangindent=1.4em\hangafter=1\makebox[1.4em][l]{$^{3}$}University of Chinese Academy of Sciences, Beijing 100049, China\par
\hangindent=1.4em\hangafter=1\makebox[1.4em][l]{$^{4}$}School of Integrated Circuits, BNRist and Frontier Science Center for Quantum Information, Tsinghua University, Beijing 100084, China\par
\smallskip
$^{\dagger}$\,Yanlin Chen and Wenyan Wang contributed equally to this work.\par
$^{*}$\,Tiefu Li, \href{mailto:litf@tsinghua.edu.cn}{litf@tsinghua.edu.cn}\qquad
$^{\S}$\,Yulong Liu, \href{mailto:liuyl@baqis.ac.cn}{liuyl@baqis.ac.cn} (corresponding authors)\par
\endgroup

\section*{Contents}
\pdfbookmark[1]{Contents}{bm.contents}
\begingroup\small\setlength{\parskip}{3pt}
\contentsrow{sec:si_comparison}{Supplementary Note \ref*{sec:si_comparison}. Device parameters in microwave cavity optomechanics}
\contentsrow{sec:si_calibration}{Supplementary Note \ref*{sec:si_calibration}. Calibration of single-photon coupling and mechanical occupation}
\contentsrow{sec:si_fabrication}{Supplementary Note \ref*{sec:si_fabrication}. Fabrication of the microwave cavity chip}
\contentsrow{sec:si_softclamp}{Supplementary Note \ref*{sec:si_softclamp}. Soft clamping and dissipation dilution in PnC membranes}
\contentsrow{sec:si_dicing}{Supplementary Note \ref*{sec:si_dicing}. Protected dicing of released membranes}
\contentsrow{sec:si_wiring}{Supplementary Note \ref*{sec:si_wiring}. Cryogenic microwave wiring and readout}
\contentsrow{sec:si_cooling}{Supplementary Note \ref*{sec:si_cooling}. Theory and analysis of optomechanical sideband cooling}
\vspace{6pt}
\contentsrow{fig:sone}{Supplementary Figure \ref*{fig:sone}. Frequency-noise calibration of single-photon coupling}
\contentsrow{fig:thermal_calibration}{Supplementary Figure \ref*{fig:thermal_calibration}. Thermal calibration of the mechanical sideband}
\contentsrow{fig:bottom_process}{Supplementary Figure \ref*{fig:bottom_process}. Fabrication sequence of the microwave cavity chip}
\contentsrow{fig:stwo}{Supplementary Figure \ref*{fig:stwo}. Optical micrographs of the microwave cavity chip}
\contentsrow{fig:sthree}{Supplementary Figure \ref*{fig:sthree}. Cryogenic microwave drive and readout wiring}
\vspace{6pt}
\contentsrow{tab:comparison}{Supplementary Table \ref*{tab:comparison}. Device parameters and cooling performance}
\contentsrow{si:references}{Supplementary References}
\endgroup
\clearpage

\begin{landscape}
\suppnote{Device parameters in microwave cavity optomechanics}{sec:si_comparison}
\noindent\begin{minipage}{\linewidth}
\makeatletter\def\@captype{table}\makeatother
\caption{\textbf{Device parameters and cooling performance of microwave optomechanical resonators.}}\label{tab:comparison}
\fontsize{8.5}{10}\selectfont
\setlength{\tabcolsep}{2.4pt}
\setlength{\jot}{1pt}
\renewcommand{\arraystretch}{1.0}
\begin{tabular*}{\linewidth}{@{}l@{\extracolsep{\fill}}>{\raggedright\arraybackslash}p{48mm}rrrrrrrrlr@{}}
\toprule
 & & \multicolumn{4}{c}{Microwave cavity} & \multicolumn{3}{c}{Mechanical mode and coupling} & \multicolumn{3}{c}{Cooling experiment}\\
\cmidrule(lr){3-6}\cmidrule(lr){7-9}\cmidrule(l){10-12}
Year and ref. & Resonator and cavity & $f_{\mathrm c}$ & $\kappa_{\mathrm i}/2\pi$ & $\kappa_{\mathrm e}/2\pi$ & $\kappa/2\pi$ & $f_{\mathrm m}$ & $\Gamma_{\mathrm m}/2\pi$ & $g_0/2\pi$ & $Q_{\mathrm m}$ & Method & $n_{\mathrm{m,min}}$\\
 & & (GHz) & (kHz) & (kHz) & (kHz) & (MHz) & (Hz) & (Hz) & & & (phonons)\\
\midrule
2011\cite{S1} & Al drum; planar LC & 7.54 & $\sim67^{\dagger}$ & 133 & $\sim200$ & 10.56 & 32 & $\sim200^{\dagger}$ & $3.3\times10^{5}$ & Sideband & $0.34\pm0.05$\\[2.5pt]
2014\cite{S2} & Nb-metallized SiN; planar Nb LC & $\sim7$ & $370\pm20$ & $1220\pm30$ & $1590\pm30$ & \stackcell{0.380\\0.560\\1.240} & \stackcell{0.42\pm0.05\\4.0\pm0.5\\4.2\pm0.5} & \stackcell{2.1\pm0.1\\2.7\pm0.1\\0.76\pm0.04} & --- & --- & ---\\[2.5pt]
2015\cite{S3} & Al-metallized SiN; 3D Al cavity and floating capacitor & $\sim5.066$ & 23.9 & $21.6^{\dagger}$ & 45.5 & 0.123 & 0.0035 & 0.22 & $3.5\times10^{7}$ & Sideband & $5.2\pm0.7$\\[1pt]
2015\cite{S4} & Al-metallized SiN; 3D Al cavity, device I & 5.23 & NR & NR & 56 & 0.242 & 0.0019 & 0.03 & --- & --- & ---\\[1pt]
2015\cite{S5} & Al drum; tunable planar LC & 7.34 & $\sim200^{\dagger}$ & $\sim2300^{\dagger}$ & $2500\pm100$ & 9.56 & $25\pm2$ & $270\pm5$ & --- & --- & ---\\[1pt]
2016\cite{S18} & Al-coated SiN PnC nanobeam; integrated planar LC & 7.965 & $384^{\dagger}$ & 896 & 1280 & 4.48 & $\simeq8$ & $41.5\pm1.0$ & $5.6\times10^{5}$ & Sideband & $0.32^{+0.04}_{-0.03}$\\[1pt]
2016\cite{S6} & Al-metallized SiN; 3D Al loop-gap cavity & 5.343 & \stackcell{297/\\29.7^{\dagger}} & 30 & \stackcell{327/\\59.7^{\dagger *}} & 0.764 & 1.0 & $7$ (est.) & $7.6\times10^{5}$ & Sideband & $0.51\pm0.12$\\[1pt]
2022\cite{S7} & Al-metallized SiN PnC; planar NbTiN loop-gap & 8.349 & $\sim48^{\dagger}$ & $\sim192^{\dagger}$ & 240 & 1.486 & 0.0010 & $0.89\pm0.11$ & $1.5\times10^{9}$ & Sideband & $0.76\pm0.16$\\[1pt]
2022\cite{S8} & NbTiN-metallized SiN; planar NbTiN LC & 7.938 & $220$--$890^{\dagger}$ & 1420 & 1640--2310 & 1.451 & 0.113 & 1.6 & $1.28\times10^{7}$ & \shortstack[l]{Optical and\\microwave} & 0.34\\[1pt]
2022\cite{S19} & Al-metallized SiN; epoxy flip-chip in a 3D Cu cavity & 4.517 & 156 & 145 & 301 & 0.7074 & 0.0088 & $\sim10$ (est.) & $8.0\times10^{7}$ & Sideband & $\simeq0.3$\\[1pt]
2023\cite{S9} & Al-metallized SiN memory; planar Nb LC & 5.78 & 82.59 & 125.6 & 208.2 & 0.720531 & 0.0100 & 2.04 & $7.2\times10^{7}$ & Sideband & 0.78\\[1pt]
2024\cite{S20} & Al drum; on-chip LC pump mode & 4.87 & NR & NR & 1060 & 9.22 & 120 & 39 & $7.7\times10^{4}$ & Noise drive & $0.77\pm0.08$\\[2.5pt]
2025\cite{S10} & Al-metallized 3C-SiC; 3D Al cavity, modes (1,1)/(1,3) & 6.077 & 80 & 120.25 & \stackcell{200.25^{\dagger}\\160^{*}} & \stackcell{0.382147\\0.871318^{\ddagger}} & \stackcell{\sim0.0066^{\dagger}\\0.00813} & \stackcell{3.3\\\sim0.55^{\S}} & $1.18\times10^{8}$ & Sideband & $0.90\pm0.03$\\[2.5pt]
2025\cite{S21} & Al-metallized SiN; epoxy flip-chip in a 3D Cu cavity & 4.554 & 340 & 1160 & $1500^{\dagger}$ & 0.7072 & 0.009 & NR & $7.9\times10^{7}$ & Feedback & $1.6\pm0.4$\\[1pt]
2026\cite{S11} & Al-metallized 3C-SiC; 3D cavity, modes (3,1)/(1,3) & 5.39 & 100 & 100.25 & 200.25 & \stackcell{0.87193\\0.88539} & \stackcell{0.00613\\0.00440} & NR & --- & --- & ---\\[1pt]
\midrule
\textbf{This work} & Metallized SiN PnC; indium-bonded planar Nb LC & 4.80 & 14.6$^{\P}$ & 4.3$^{\P}$ & $18.9^{\dagger\P}$ & 1.48 & $\simeq0.126^{\P}$ & 0.73$^{\P}$ & $1.17\times10^{7}$ & Sideband & \textbf{0.58\,$\pm$\,0.04}\\[1pt]
\bottomrule
\end{tabular*}
\par\smallskip
\raggedright\footnotesize
$f_{\mathrm c}$ and $f_{\mathrm m}$ are the cavity and mechanical resonance frequencies. The total cavity linewidth is $\kappa=\kappa_{\mathrm i}+\kappa_{\mathrm e}$, where $\kappa_{\mathrm i}$ and $\kappa_{\mathrm e}$ are the internal loss and external coupling rates. $\Gamma_{\mathrm m}$ is the intrinsic mechanical energy-decay rate and $g_0$ is the single-photon coupling rate. For multiple mechanical modes, stacked entries follow the mode order listed. Slashes indicate different probe powers. NR denotes a parameter not reported in the source, and a dash denotes an entry with no cooling result tabulated here.
\par\smallskip
$Q_{\mathrm m}$ and $n_{\mathrm{m,min}}$ are the mechanical quality factor and lowest measured mean phonon occupation in the cooling comparison. Sideband denotes microwave sideband cooling. The other methods use optical and microwave pumps, band-limited noise at the red sideband, or measurement-based feedback, as indicated. $^{*}$The linewidth used for the cooling comparison is 59.7 kHz ($\simeq60$ kHz) at high probe power for the 3D loop-gap cavity\cite{S6} and 160 kHz at 20 dBm drive power for the 3C-SiC membrane\cite{S10}.
\par\smallskip
$^{\dagger}$Parameter conversion. $^{\ddagger}$Frequency values differ within the source. $^{\S}$Approximate value read from a figure. $^{\P}$Cavity rates for this work are from main-text Fig.~3, with $\kappa$ obtained by summation. The value of $g_0$ is calibrated. The two $-24$ dBm ringdowns in main-text Fig.~4b give the weak-drive estimate $\Gamma_{\mathrm m}/(2\pi)\simeq0.126$ Hz under the assumption of negligible residual optomechanical damping.
\end{minipage}\par
\end{landscape}

Supplementary Table~\ref{tab:comparison} compares resonance and coupling parameters with the cooling results for membrane, drumhead and nanobeam devices. Metallic drumheads can provide larger $g_0$, whereas highly stressed SiN and 3C-SiC membranes can combine low mechanical decay rates with independently optimized microwave cavities. Comparisons across devices depend on temperature, mechanical mode and drive conditions. The SiN nanobeam cooling result refers to the 4.48 MHz in-plane flexural mode\cite{S18}.

For the bonded device in main-text Fig. 3, $\kappa_{\mathrm i}/(2\pi)=14.6$ kHz, $\kappa_{\mathrm e}/(2\pi)=4.3$ kHz, the total linewidth is $\kappa/(2\pi)=18.9$ kHz, $\eta\simeq0.228$, and the single-photon coupling rate is $g_0/(2\pi)=0.73$ Hz. The process is characterized by batch release and controllable assembly. The single-photon cooperativity, $C_0=4g_0^2/(\kappa\Gamma_{\mathrm m})$, should be determined using parameters from the same device at the same temperature and is distinct from the pump-enhanced cooperativity $C=C_0n_{\mathrm{coh}}$. Cooling performance also depends on mechanical thermalization and effective cavity noise.

\suppnote{Calibration of single-photon coupling and mechanical occupation}{sec:si_calibration}
The vacuum optomechanical coupling rate $g_0$ describes the coupling strength between a single photon and mechanical zero-point motion. The frequency-noise calibration method\cite{S12} avoids separately calibrating the displacement-to-frequency conversion coefficient and the effective mass. We define the two-sided frequency-fluctuation spectrum $S_{\omega\omega}^{(2)}(\Omega)$ in angular frequency $\Omega$, such that $\langle\delta\omega_{\mathrm c}^2\rangle=\int S_{\omega\omega}^{(2)}(\Omega)\,\mathrm d\Omega/(2\pi)$. When $n_{\mathrm m}\gg1$, the mechanical mode is in thermal equilibrium and probe-induced dynamical backaction is negligible,
\begin{equation}
S_{\omega\omega}^{(2)}(\Omega)=G_x^2S_{xx}^{(2)}(\Omega)\simeq
g_0^2\frac{2\Omega_{\mathrm m}}{\hbar}
\frac{2\Gamma_{\mathrm m}k_{\mathrm B}T}
{(\Omega^2-\Omega_{\mathrm m}^2)^2+\Gamma_{\mathrm m}^2\Omega^2}.
\label{eq:si_spectrum}
\end{equation}
Here, $G_x=\partial\omega_{\mathrm c}/\partial x$, $\Omega_{\mathrm m}$ and $\Gamma_{\mathrm m}$ are the mechanical resonance angular frequency and energy-decay rate, respectively, and $T$ is the mechanical-mode temperature. In the high-$Q$ approximation, integration of the two-sided spectrum gives
\begin{equation}
\langle\delta\omega_{\mathrm c}^2\rangle=
\int_{-\infty}^{\infty}S_{\omega\omega}^{(2)}(\Omega)\frac{\mathrm d\Omega}{2\pi}
\simeq S_{\omega\omega}^{(2)}(\Omega_{\mathrm m})\frac{\Gamma_{\mathrm m}}{2}
\simeq2n_{\mathrm m}g_0^2.
\label{eq:si_variance}
\end{equation}
Supplementary Equation~\eqref{eq:si_variance} uses the classical limit $n_{\mathrm m}\simeq k_{\mathrm B}T/(\hbar\Omega_{\mathrm m})$. At low occupation, the full variance of the symmetrized spectrum is $(2n_{\mathrm m}+1)g_0^2$, and $2n_{\mathrm m}g_0^2$ cannot be used directly. To match the spectrum analyser, we set $f=\Omega/(2\pi)$ and use the one-sided signal spectrum per hertz, $S_{II}^{(1)}(f)$. After subtracting the measurement background,
\begin{equation}
S_{II}^{(1)}(f)=\frac{2K(2\pi f)}{(2\pi f)^2}S_{\omega\omega}^{(2)}(2\pi f).
\label{eq:si_transfer}
\end{equation}
The phase-to-measurement-signal transfer function $K(\Omega)$ depends on detuning, coupling efficiency, cavity linewidth and probe power. A known phase modulation, $\phi(t)=\phi_0\cos(\Omega_{\mathrm{mod}}t)$, is applied to the microwave source, and the calibration peak is recorded using the same measurement chain and gain as the thermal noise. Defining the peak value of the one-sided calibration spectrum as $S_{\mathrm{cal,pk}}$ gives
\begin{equation}
K(\Omega_{\mathrm{mod}})\simeq\frac{2S_{\mathrm{cal,pk}}\,\mathrm{ENBW}}{\phi_0^2}.
\label{eq:si_phasecal}
\end{equation}
The equivalent noise bandwidth (ENBW) is expressed in hertz, and $S_{\mathrm{cal,pk}}\,\mathrm{ENBW}$ gives the background-subtracted calibration-peak area $A_{\mathrm{cal}}$. Integration of the mechanical Lorentzian over frequency in hertz gives $A_{\mathrm{mech}}$. If the instrumental bandwidth is much smaller than the mechanical linewidth, $A_{\mathrm{mech}}=S_{\mathrm{mech,pk}}\Gamma_{\mathrm m}/4$, where $\Gamma_{\mathrm m}$ is expressed in radians per second. Setting $\Omega_{\mathrm{mod}}$ close to $\Omega_{\mathrm m}$ and correcting for the difference in the transfer function at the two frequencies yields
\begin{equation}
g_0^2\simeq\frac{\phi_0^2\Omega_{\mathrm{mod}}^2}{4n_{\mathrm m}}
\frac{K(\Omega_{\mathrm{mod}})}{K(\Omega_{\mathrm m})}
\frac{A_{\mathrm{mech}}}{A_{\mathrm{cal}}}.
\label{eq:si_g0}
\end{equation}
In Supplementary Fig.~\ref{fig:sone}a, the probe tone (cyan) lies one mechanical frequency $\Omega_{\mathrm m}$ above the cavity resonance frequency $\omega_{\mathrm c}$, and the calibration tone (purple) is separated from the probe by $\delta$. The black points in Supplementary Figs.~\ref{fig:sone}b and \ref{fig:sone}c are measurements, and the red curves are Lorentzian fits. The centre frequencies of the phase-calibration and mechanical-noise peaks are approximately 214.2 and 200.1 Hz, respectively.

\par\addvspace{8pt}\noindent\begin{minipage}{\linewidth}
\makeatletter\def\@captype{figure}\makeatother
\centering
\includegraphics[width=\textwidth]{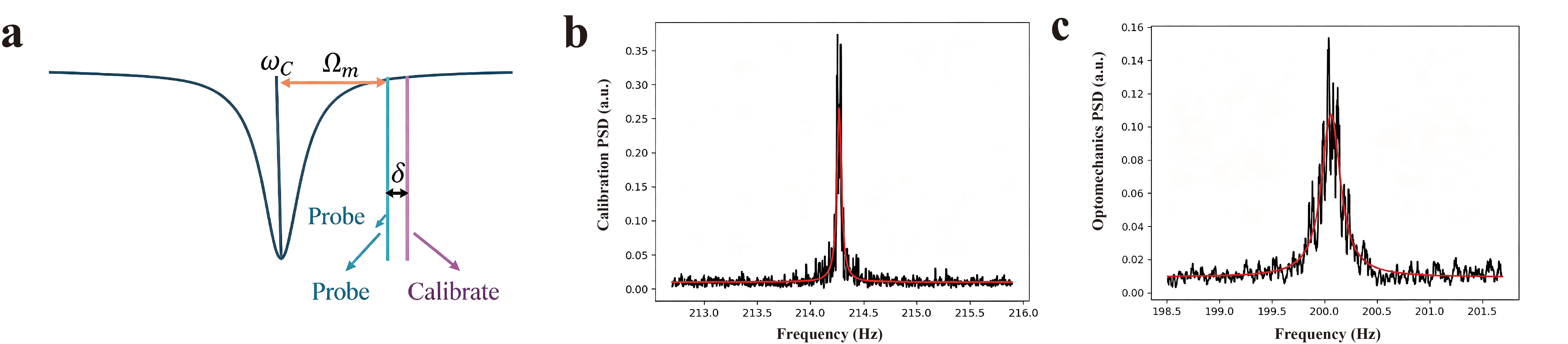}
\caption{\textbf{Frequency-noise calibration of the single-photon coupling rate.} \textbf{a}, Frequency configuration of the cavity response, probe tone and phase-modulation calibration tone. \textbf{b}, Power spectrum of the phase-modulation calibration peak. \textbf{c}, Power spectrum of the mechanical thermal-noise peak. Black points are measurements and red curves are Lorentzian fits.}\label{fig:sone}
\end{minipage}\par\addvspace{6pt}

In addition to the phase-modulation calibration, Supplementary Fig.~\ref{fig:thermal_calibration} shows the integrated mechanical-sideband signal as a function of sample-holder temperature. The red points are measurements and the black dashed line is the linear thermal-calibration fit. The lowest-temperature points deviate from the linear trend, so the sample-holder temperature alone should not be treated as a direct measure of the mechanical-mode temperature in this regime. This thermal-area calibration supports the occupation analysis in the main text and is distinct from the phase-modulation determination of {\mbox{$g_0$}} above.

\par\addvspace{8pt}\noindent\begin{minipage}{\linewidth}
\makeatletter\def\@captype{figure}\makeatother
\centering
\includegraphics[width=.65\textwidth]{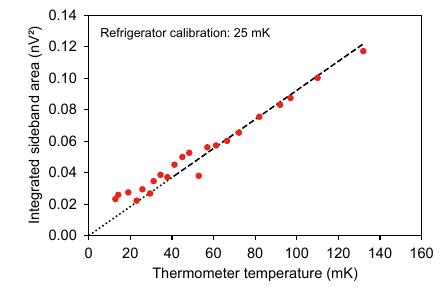}
\caption{\textbf{Thermal calibration of the mechanical-sideband signal.} Integrated mechanical-sideband power versus sample-holder temperature. Red points are measurements and the black dashed line is the linear fit. The low-temperature points deviate from the linear trend.}\label{fig:thermal_calibration}
\end{minipage}\par\addvspace{6pt}

\suppnote{Fabrication of the microwave cavity chip}{sec:si_fabrication}

The bottom microwave-cavity chip is fabricated on a 500-$\mu$m-thick, high-resistivity Si(100) substrate and integrates a lumped-element Nb LC resonator, Si supports and In bonding pillars. The fabrication proceeds through four stages: Si etching to define supports, Nb deposition and circuit patterning, deep Si etching, and In pillar growth (Supplementary Fig.~\ref{fig:bottom_process}a--d). These steps define the microwave circuit, mechanical contact regions and recessed bonding regions on the same chip.

\paragraph*{Si etching to define supports}

A lithographic mask first defines the shallow-etch regions while protecting the Si regions intended to serve as supports. Selective removal of the exposed Si leaves raised support platforms relative to the surrounding surface. After pattern transfer and removal of the temporary mask, the chip has the support geometry shown in panel a. The retained Si regions provide defined contact locations for subsequent flip-chip assembly. The shallow-etch step establishes the relative elevation of the support and surrounding surfaces; its contribution to the membrane--electrode spacing must therefore be considered together with the Nb-film thickness and the contacting geometry of the upper chip.

\paragraph*{Nb deposition and circuit patterning}

A 100-nm-thick Nb film is deposited on the patterned Si substrate by magnetron sputtering. Lithography and reactive-ion etching then define the LC resonator, coupling electrodes, feedline and ground regions. S1813 photoresist is spin-coated at 3000 rpm for 1 min and baked at 115 $^{\circ}$C for 2 min. After exposure, the pattern is developed in MF319 at room temperature for 1 min and rinsed with deionized water. The nominal etch depth for circuit patterning is 117 nm, removing Nb from the exposed regions to define the circuit boundaries. After pattern transfer and resist removal, the retained Nb forms the microwave circuit shown in panel b, whereas the exposed Si regions are available for subsequent selective deep etching.

\paragraph*{Deep Si etching}

A further lithographic step defines the deep-etch openings while protecting the Si supports and the regions carrying the Nb circuitry. Deep reactive-ion etching removes 10 $\mu$m of Si within the selected openings, referenced to the local Si surface at the start of this step. This creates recessed non-contact regions while retaining the supports and circuit-bearing regions at a higher elevation (panel c). The recesses provide space for the In pillars and their deformation during bonding and reduce interference from regions outside the intended contact areas. Thus, the shallow etch establishes the support-related height difference, whereas the deep etch provides local clearance for assembly.

\paragraph*{In pillar growth}

In pillars are subsequently formed at the designated bonding sites within the deep-etched recesses (panel d). The pillar height is 15 $\mu$m, measured from the local base of each pillar. The pillars are distributed along the peripheral bonding regions in accordance with the positions of the Si supports and the central Nb circuit. The completed bottom chip is then ready for alignment and flip-chip bonding to the SiN mechanical-resonator chip. During bonding, the In pillars deform to form the joints, while the Si supports provide the designed contact reference. The final membrane--electrode gap depends on the actual contact configuration, the relative elevations of the supports and electrode, chip parallelism and the compressed pillar geometry; it is not determined simply by subtracting the recess depth from the as-grown pillar height.

\par\addvspace{8pt}\noindent\begin{minipage}{\linewidth}
\makeatletter\def\@captype{figure}\makeatother

\centering

\includegraphics[width=.88\textwidth,height=.54\textheight,keepaspectratio]{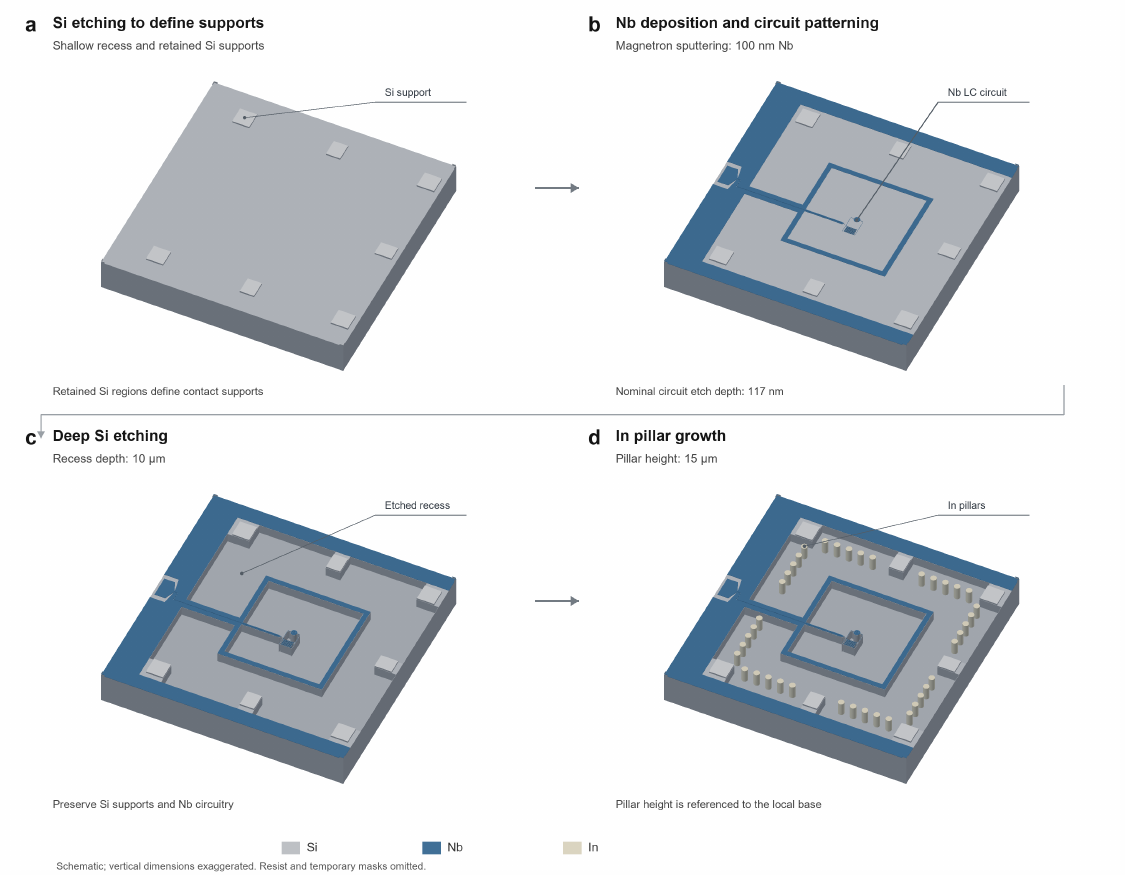}

\caption{\textbf{Three-dimensional fabrication sequence of the bottom microwave-cavity chip.} \textbf{a}, Selective Si etching defines raised support platforms. \textbf{b}, Magnetron sputtering deposits a 100-nm-thick Nb film, followed by lithography and etching to form the LC resonator and associated circuitry; the nominal circuit-patterning etch depth is 117 nm. \textbf{c}, Selected Si regions are deep-etched by 10 $\mu$m while retaining the supports and circuit-bearing regions. \textbf{d}, In pillars with a height of 15 $\mu$m are formed at the designated sites within the recesses for subsequent flip-chip bonding to the SiN mechanical-resonator chip. Grey, blue and light beige denote silicon (Si), niobium (Nb) and indium (In), respectively. LC denotes the inductor--capacitor resonator. The in-plane outlines follow the existing bottom-chip layout. Vertical dimensions are exaggerated, and photoresist and temporary masks are omitted.}\label{fig:bottom_process}

\end{minipage}\par\addvspace{6pt}

Supplementary Fig.~\ref{fig:stwo}a shows an optical photograph of the Nb-film LC resonator chip, with a peripheral ground frame and the resonant circuit and feedline at the centre. Supplementary Fig.~\ref{fig:stwo}b shows a magnified view of the central meander inductor, shunt capacitor and coupling electrodes.

\par\addvspace{8pt}\noindent\begin{minipage}{\linewidth}
\makeatletter\def\@captype{figure}\makeatother
\centering
\includegraphics[width=\linewidth]{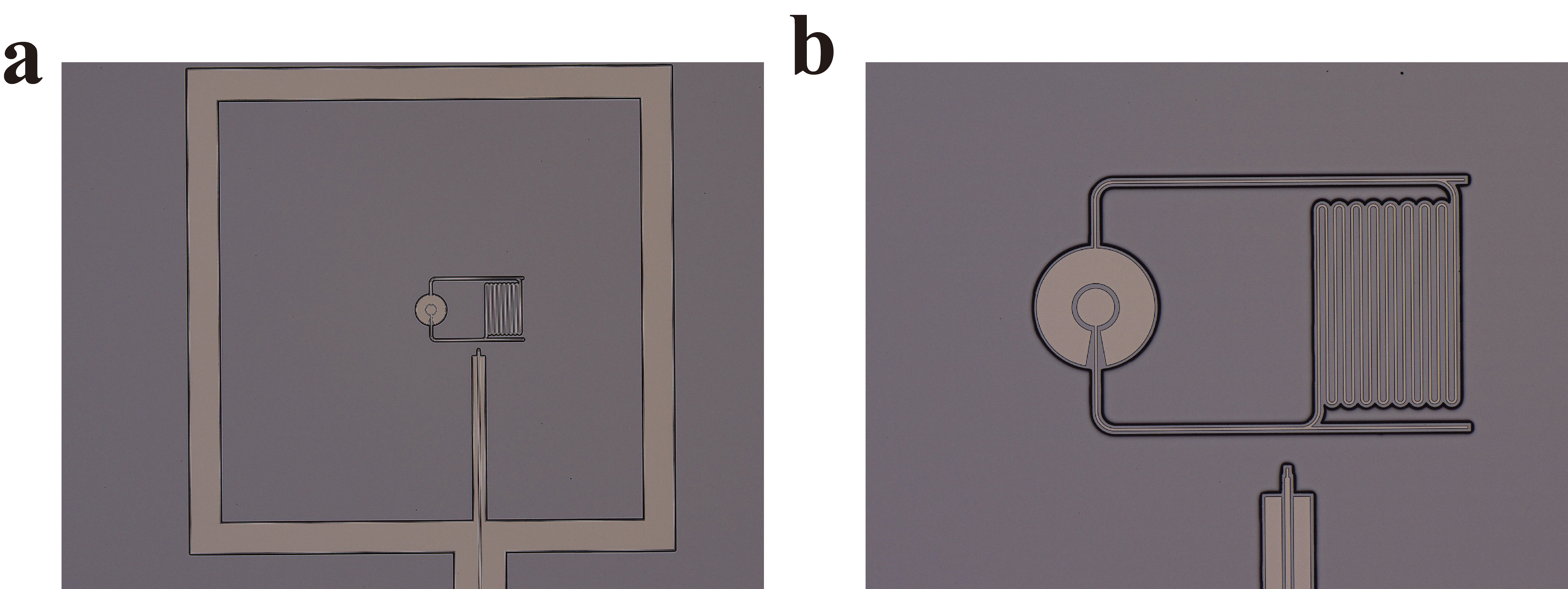}
\caption{\textbf{Optical micrographs of the niobium microwave-cavity chip.} \textbf{a}, Overall chip structure, including the ground frame, central inductor--capacitor resonant circuit and feedline. \textbf{b}, Magnified view of the central circuit, showing the meander inductor, shunt capacitor and coupling electrodes.}\label{fig:stwo}
\end{minipage}\par\addvspace{6pt}

\suppnote{Soft clamping and dissipation dilution in PnC membranes}{sec:si_softclamp}
A PnC localizes the vibrational mode in the central defect region, so that its amplitude decays exponentially before reaching the rigid boundary. This greatly reduces the mode curvature required near the clamping points by the hard-clamped boundary conditions, $u=\partial u/\partial n=0$. Such ``soft'' boundary conditions substantially reduce the boundary bending energy that dominates dissipation in conventional uniform membranes, allowing the full potential of dissipation dilution to be realized. The conditions for soft clamping and dissipation dilution can be understood from the relative contributions of energy stored under tensile stress and bending losses\cite{S13,S14,S15}.

Intrinsic material loss can be described by a complex Young's modulus, $E=E_1+\mathrm iE_2$, with loss tangent $Q_{\mathrm{int}}^{-1}\equiv E_2/E_1$. The energy dissipated per unit volume in one oscillation cycle is proportional to the bending strain energy, which depends on the square of the mode curvature. For a membrane with out-of-plane displacement $u(x,y)$, the total mechanical energy $W$ is dominated by the static tensile stress $\sigma$ (tensile energy), whereas the energy loss per cycle $\Delta W$ arises mainly from bending deformation. Their relationship is expressed as
\begin{equation}
Q^{-1}=\frac{\Delta W}{2\pi W}.
\label{eq:si_Qdefinition}
\end{equation}
When membrane tension dominates, soft clamping suppresses boundary losses and bending is the dominant loss mechanism, the quality factor can be written in the following geometrical scaling form\cite{S13,S14,S15}:
\begin{equation}
Q^{-1}\simeq\xi\frac{E}{\sigma}\left(\frac{h}{a}\right)^2Q_{\mathrm{int}}^{-1}(h).
\label{eq:si_Qscaling}
\end{equation}
Here, $a$ is the lattice constant or a characteristic length scale of the mode geometry, $h$ is the membrane thickness, $E$ and $\sigma$ are Young's modulus and tensile stress, respectively, $\xi$ is a dimensionless coefficient that depends on geometry and mode, and $Q_{\mathrm{int}}(h)$ is the thickness-dependent intrinsic material quality factor. The factor $(E/\sigma)(h/a)^2$ is dimensionless, and its specific coefficient must be determined from the mode curvature and stress distribution. Thinner samples do not necessarily have higher $Q$ factors because surface losses also vary with thickness\cite{S16,S17}. The differences between the 50- and 100-nm samples in this work therefore need to be assessed in conjunction with their respective stresses, geometries and statistical uncertainties.

\suppnote{Protected dicing of released membranes}{sec:si_dicing}
The released mechanical-resonator membranes are extremely fragile. Conventional diamond-blade dicing generates strong vibrations, and the cooling water supplied during cutting can readily break the membranes. We temporarily bond the membrane side of the sample wafer to another silicon wafer using an adhesive, together with isolation and protection of the resonator backside. This temporary bonding protects the membranes from damage caused by vibration and water flow during dicing. After cutting, individual resonator membranes are obtained and can be used efficiently to fabricate various optomechanical devices. The dicing process can accommodate different resonator sizes according to the required dimensions, enabling efficient preparation of resonator membranes.

\suppnote{Cryogenic microwave wiring and readout}{sec:si_wiring}
The cryogenic microwave measurement chain comprises five parts: room-temperature signal generation, input attenuation, signal separation at the sample, low-noise amplification and room-temperature acquisition. Following the published cryostat-stage layout\cite{S10}, Supplementary Fig.~\ref{fig:sthree} relates these functions to cavity spectroscopy, coupling calibration, mechanical ringdown and sideband cooling in this work. The device is mounted on a mechanical vibration-isolation structure at the mixing-chamber stage and thermally connected to the low-temperature platform through thermal anchors. The wiring distinguishes input thermalization and output amplification by cryostat stage. Specific attenuation levels, filter cutoff frequencies and gains are not listed in the diagram; these parameters are determined by calibration of the experimental wiring.

The red-sideband cooling tone is set to $\omega_{\mathrm p}=\omega_{\mathrm c}-\Omega_{\mathrm m}$. A weak probe tone measures the cavity response, and a phase-modulation calibration tone is used for the $g_0$ calibration described in the single-photon coupling calibration section. Mechanical ringdown measurements require gating of the drive or readout sequence. The measurement modes are configured separately to avoid simultaneously applying unnecessary strong drives to the sample. Signals are combined or switched at room temperature and transmitted to the cryogenic device through coaxial cables.

The attenuators and coaxial cables in the input chain are thermally anchored at each cryostat stage to reduce the transmission of room-temperature noise to the sample. Filtering near the sample suppresses out-of-band signals. The actual incident sample power $P_{\mathrm{in}}$ should be obtained by correcting the source power for the insertion losses of cables, attenuators, combiners and other components. The signal-generator reading cannot be used directly as the power incident on the device. The total attenuation and output gain should be calibrated separately at different frequencies.

This experiment uses single-port reflection measurements, with a circulator separating incident and reflected signals. After isolation and filtering, the output signal is sent to a 4 K high-electron-mobility transistor (HEMT) amplifier and a room-temperature amplifier. A vector network analyser then measures the cavity response, or a spectrum/in-phase-and-quadrature (I/Q) analysis channel measures the mechanical sidebands. Isolators suppress reverse noise from the amplifier, while the HEMT reduces the contribution of subsequent electronics to the input-referred noise. To prevent the strong pump carrier from consuming the dynamic range of the amplification chain, a copy of the pump from the same source is adjusted in amplitude and phase and coupled into the output chain through a separate branch, cancelling the coherent carrier before it enters the HEMT. The left-hand branch in Supplementary Fig.~\ref{fig:sthree} shows one attenuator at each cryostat stage and a low-pass filter at the intermediate stage.

The incident and reflected signals are separated through the circulator. The gain, phase and delay of the measurement chain must be corrected in the model. The power reflectance in Fig. 3 is denoted by $|S_{11}|^2$. The intracavity pump photon number and the actual incident power satisfy
\begin{equation}
n_{\mathrm{coh}}=\frac{\kappa_{\mathrm e}P_{\mathrm{in}}}{\hbar\omega_{\mathrm p}\left[(\kappa/2)^2+\Delta^2\right]}.
\label{eq:si_nc}
\end{equation}
Before extracting the mechanical occupation, the chain gain, added noise, total cavity linewidth and external coupling rate should all be determined, and the linear relationship between the mechanical-sideband area and temperature under weak probing should be verified. As the cooling power increases, the linearity of the amplification chain should be checked, and the mechanical peak and surrounding noise background should be recorded together to distinguish mechanical cooling from increased cavity noise and bath heating. This treatment corresponds to the noise and cooling models in main-text Eqs. (3) and (4). Numerical analysis should use the parameters from main-text Fig. 3, $\kappa/(2\pi)=18.9$ kHz and $\eta\simeq0.228$. The output spectrum in main-text Eq. (3) includes correlations between cavity noise and the mechanical response. These terms should be retained in fitting to avoid interpreting noise squashing directly as a smaller mechanical variance\cite{S7,S8}.

\par\addvspace{8pt}\noindent\begin{minipage}{\linewidth}
\makeatletter\def\@captype{figure}\makeatother
\centering
\includegraphics[width=.87\textwidth,height=.57\textheight,keepaspectratio]{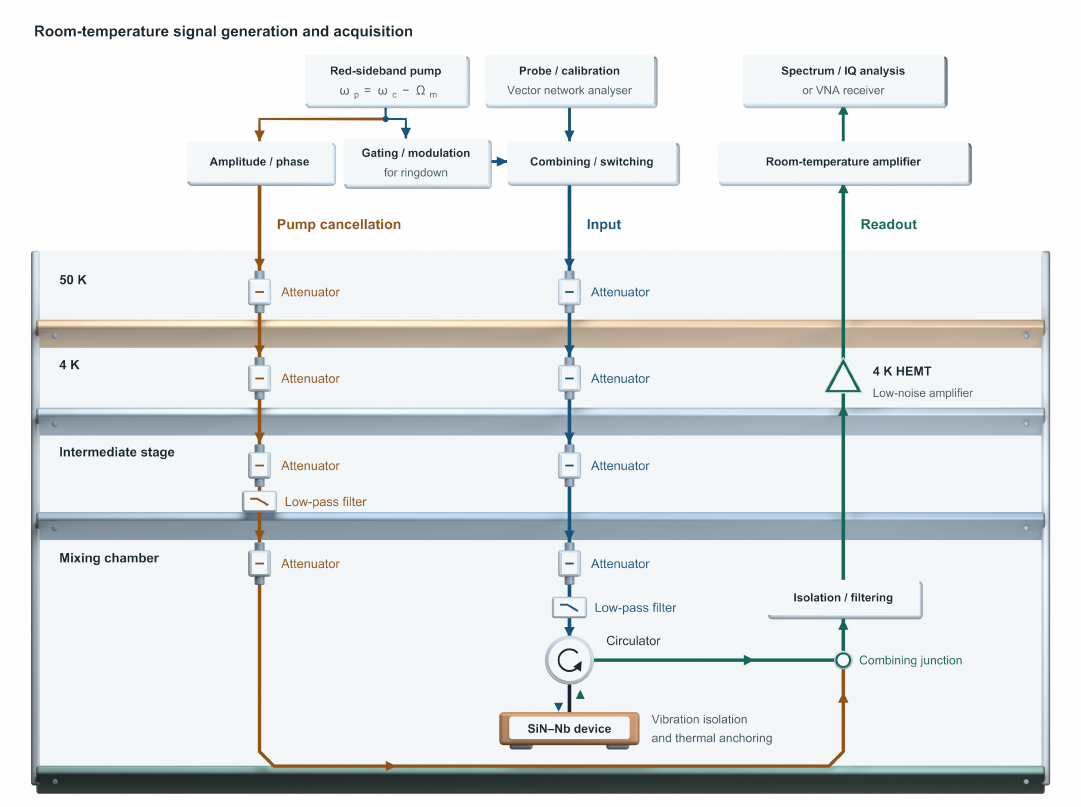}
\caption{\textbf{Microwave drive and readout wiring in the dilution refrigerator.} Input attenuation and thermalization, signal separation at the sample, pump cancellation and amplified output readout are shown by cryostat stage. From left to right, the three branches carry the pump-cancellation, input and readout signals.}\label{fig:sthree}
\end{minipage}\par\addvspace{6pt}
\suppnote{Theory and analysis of optomechanical sideband cooling}{sec:si_cooling}

This note describes the theory of sideband cooling and the analysis of cavity reflectance, mechanical ringdowns and output noise spectra. At each source-power setting, the measured records are aligned and interpolated over their common range, averaged, and fitted once.

To distinguish coherent driving from thermal noise, $n_{\mathrm{coh}}$ denotes the coherent intracavity photon number, $n_c$ denotes the effective cavity thermal occupation, and $n_b$ denotes the mechanical-bath occupation. These correspond to the coherent pump population, $n_{\mathrm c}^{\mathrm{th}}$ and $n_{\mathrm m}^{\mathrm{th}}$, respectively, in the main text. The intrinsic and total mechanical energy-decay rates are denoted by $\gamma_0$ and $\gamma_{\mathrm{eff}}$, corresponding to $\Gamma_{\mathrm m}$ and $\Gamma_{\mathrm{tot}}$ in the main text. Angular-frequency rates are used in the theory; rates quoted in hertz are divided by $2\pi$. The drive frequency $\omega_d$ is the pump frequency $\omega_{\mathrm p}$ of the main text.

\subsection*{Hamiltonian and linearized interaction}

We consider an optomechanical system comprising a single microwave cavity mode coupled to a single mechanical mode. The annihilation operators for the cavity and mechanical modes are denoted by \(\hat a\) and \(\hat b\), respectively, with \([\hat a,\hat a^\dagger]=[\hat b,\hat b^\dagger]=1\). The mechanical displacement is expressed as \(\hat x=x_{\mathrm{zpf}}(\hat b+\hat b^\dagger)\), where \(x_{\mathrm{zpf}}=\sqrt{\hbar/(2m_{\mathrm{eff}}\Omega_m)}\) is the zero-point displacement amplitude, \(m_{\mathrm{eff}}\) is the effective mechanical mass, and \(\Omega_m\) is the mechanical resonance angular frequency. Mechanical displacement modulates the cavity resonance frequency. Expanding the cavity frequency about the equilibrium position as \(\omega_c(x)\simeq\omega_c-(g_0/x_{\mathrm{zpf}})x\) yields the dispersive radiation-pressure interaction. In the presence of a coherent drive at angular frequency \(\omega_d\), the Hamiltonian in the laboratory frame is
\begin{equation}
\begin{aligned}
\hat H={}&
\hbar\omega_c\hat a^\dagger\hat a+
\hbar\Omega_m\hat b^\dagger\hat b-
\hbar g_0\hat a^\dagger\hat a(\hat b+\hat b^\dagger)\\
&+i\hbar\sqrt{\kappa_d}
\left[
s_{\mathrm{in}}e^{-i\omega_dt}\hat a^\dagger
-s_{\mathrm{in}}^*e^{i\omega_dt}\hat a
\right].
\end{aligned}
\label{eq:cooling_1}
\end{equation}
Here, \(g_0\) is the single-photon optomechanical coupling rate, \(\kappa_d\) is the cavity coupling rate to the drive port, and the incident field amplitude satisfies \(P_{\mathrm{in}}=\hbar\omega_d|s_{\mathrm{in}}|^2\). Throughout this derivation, \(\kappa\) denotes the total cavity energy decay rate and \(\gamma_0\) denotes the intrinsic mechanical energy decay rate. The corresponding amplitude decay rates are therefore \(\kappa/2\) and \(\gamma_0/2\), respectively. Frequencies and linewidths are expressed in angular-frequency units.

Transforming to a frame rotating at the drive frequency, we decompose the cavity and mechanical operators into their steady-state mean values and fluctuations, \(\hat a=\alpha+\hat d\) and \(\hat b=\beta+\hat c\). The displacement of the mechanical equilibrium position induced by the static radiation-pressure force is absorbed into the effective detuning, \(\Delta=\omega_d-\omega_c+g_0(\beta+\beta^*)\). Near a stable operating point, the coherent intracavity field satisfies
\begin{equation}
\alpha=\frac{\sqrt{\kappa_d}\,s_{\mathrm{in}}}{\kappa/2-i\Delta},
\qquad
n_{\mathrm{coh}}=|\alpha|^2
=\frac{\kappa_d P_{\mathrm{in}}}
{\hbar\omega_d[(\kappa/2)^2+\Delta^2]}.
\label{eq:cooling_2}
\end{equation}
For a sufficiently strong coherent drive, with fluctuations small compared with the mean field, the third-order fluctuation term \(\hat d^\dagger\hat d(\hat c+\hat c^\dagger)\) can be neglected. Choosing the phase convention such that \(\alpha\) is real and defining the enhanced coupling rate \(G=g_0\sqrt{n_{\mathrm{coh}}}\), we obtain the linearized Hamiltonian
\begin{equation}
\frac{\hat H_{\mathrm{lin}}}{\hbar}
=-\Delta\hat d^\dagger\hat d+
\Omega_m\hat c^\dagger\hat c-
G(\hat d+\hat d^\dagger)(\hat c+\hat c^\dagger).
\label{eq:cooling_3}
\end{equation}
The mechanical occupation is defined as \(n_m=\langle\hat c^\dagger\hat c\rangle\), representing the mean number of phonons associated with fluctuations about the driven equilibrium position. It excludes the coherent contribution associated with the static displacement. For a red-detuned drive, \(\Delta\simeq-\Omega_m\), in the resolved-sideband regime, \(\Omega_m\gg\kappa\), the counter-rotating terms oscillating at approximately \(2\Omega_m\) can be neglected within the rotating-wave approximation. The interaction Hamiltonian then becomes
\begin{equation}
\hat H_{\mathrm{int}}^{\mathrm{RWA}}
=-\hbar G
\left(\hat d^\dagger\hat c+\hat d\hat c^\dagger\right).
\label{eq:cooling_4}
\end{equation}
This interaction exchanges excitations between the cavity fluctuations and the mechanical mode. Mechanical phonons are converted into cavity photons, which subsequently escape through the cavity dissipation channels, thereby removing energy from the mechanical oscillator. This linearized description provides the starting point for the theory of optomechanical cooling. \cite{CoolingReview}

\subsection*{Dissipation, noise baths and dynamical backaction}

To include both dissipation and fluctuations, we introduce the electromagnetic input-noise operators \(\hat a_{j,\mathrm{in}}\) and the mechanical bath-noise operator \(\hat b_{\mathrm{in}}\). The resulting quantum Langevin equations are
\begin{equation}
\begin{aligned}
\dot{\hat d}
&=\left(i\Delta-\frac{\kappa}{2}\right)\hat d
+iG(\hat c+\hat c^\dagger)
+\sum_j\sqrt{\kappa_j}\,\hat a_{j,\mathrm{in}},\\[4pt]
\dot{\hat c}
&=\left(-i\Omega_m-\frac{\gamma_0}{2}\right)\hat c
+iG(\hat d+\hat d^\dagger)
+\sqrt{\gamma_0}\,\hat b_{\mathrm{in}},
\end{aligned}
\qquad
\kappa=\sum_j\kappa_j.
\label{eq:cooling_5}
\end{equation}
The sum includes both external coupling channels and internal cavity loss channels. For mutually independent, unsqueezed Markovian thermal baths, the nonvanishing noise correlations are
\begin{equation}
\begin{aligned}
\langle\hat a_{j,\mathrm{in}}^\dagger(t)
\hat a_{k,\mathrm{in}}(t')\rangle
&=n_j\delta_{jk}\delta(t-t'),\\
\langle\hat a_{j,\mathrm{in}}(t)
\hat a_{k,\mathrm{in}}^\dagger(t')\rangle
&=(n_j+1)\delta_{jk}\delta(t-t'),\\
\langle\hat b_{\mathrm{in}}^\dagger(t)\hat b_{\mathrm{in}}(t')\rangle
&=n_b\delta(t-t'),\\
\langle\hat b_{\mathrm{in}}(t)\hat b_{\mathrm{in}}^\dagger(t')\rangle
&=(n_b+1)\delta(t-t').
\end{aligned}
\label{eq:cooling_6}
\end{equation}
Here, \(n_b\) is the occupation of the mechanical bath at frequency \(\Omega_m\), and \(n_j\) is the occupation of the \(j\)th electromagnetic bath. If the noise spectra of the electromagnetic baths are approximately frequency independent over the relevant sidebands, an effective cavity thermal occupation can be defined as
\begin{equation}
n_c=\frac{\sum_j\kappa_j n_j}{\kappa}.
\label{eq:cooling_7}
\end{equation}
The quantity \(n_c\) characterizes incoherent cavity thermal fluctuations and is distinct from the coherent intracavity photon number \(n_{\mathrm{coh}}\). When the modification of the cavity fluctuations by the mechanical mode is negligible, \(n_c\) equals the mean intracavity thermal photon number after subtraction of the coherent field.

Using the Fourier-transform convention \(\hat O[\omega]=\int_{-\infty}^{+\infty}dt\,e^{i\omega t}\hat O(t)\), the bare cavity and mechanical susceptibilities are
\begin{equation}
\chi_c(\omega)=
\frac{1}{\kappa/2-i(\omega+\Delta)},
\qquad
\chi_{m,0}(\omega)=
\frac{1}{\gamma_0/2-i(\omega-\Omega_m)}.
\label{eq:cooling_8}
\end{equation}
Substituting the cavity response into the mechanical equation shows that the mechanical oscillator experiences both the fluctuating force from its thermal bath and a feedback force arising from its displacement-induced modulation of the cavity field. In the weak-coupling approximation, near the mechanical resonance, the effective mechanical susceptibility satisfies
\begin{equation}
\chi_{m,\mathrm{eff}}^{-1}(\omega)
\simeq
\chi_{m,0}^{-1}(\omega)
+G^2\left[\chi_c(\omega)-\chi_c^*(-\omega)\right].
\label{eq:cooling_9}
\end{equation}
The real part of the additional term modifies the mechanical damping, whereas its imaginary part shifts the mechanical resonance frequency. Evaluating this term near \(\omega\simeq\Omega_m\) gives the dynamical backaction damping rate and optical spring shift,
\begin{equation}
\begin{aligned}
\Gamma_{\mathrm{opt}}
&=
G^2\kappa
\left[
\frac{1}{(\kappa/2)^2+(\Delta+\Omega_m)^2}
-
\frac{1}{(\kappa/2)^2+(\Delta-\Omega_m)^2}
\right],\\[4pt]
\delta\Omega_m
&=
G^2
\left[
\frac{\Delta+\Omega_m}
{(\kappa/2)^2+(\Delta+\Omega_m)^2}
+
\frac{\Delta-\Omega_m}
{(\kappa/2)^2+(\Delta-\Omega_m)^2}
\right].
\end{aligned}
\label{eq:cooling_10}
\end{equation}
The effective mechanical energy decay rate and resonance frequency are therefore \(\gamma_{\mathrm{eff}}=\gamma_0+\Gamma_{\mathrm{opt}}\) and \(\Omega_{\mathrm{eff}}=\Omega_m+\delta\Omega_m\), respectively. Near the red sideband, anti-Stokes scattering is enhanced, generally yielding \(\Gamma_{\mathrm{opt}}>0\) and hence additional mechanical damping.

\subsection*{Scattering processes and steady-state occupation}

Determining the phonon occupation requires accounting for the force fluctuations accompanying dynamical backaction, in addition to the induced damping. We define the anti-Stokes and Stokes scattering coefficients for a vacuum electromagnetic bath as
\begin{equation}
A_-=
\frac{G^2\kappa}
{(\kappa/2)^2+(\Delta+\Omega_m)^2},
\qquad
A_+=
\frac{G^2\kappa}
{(\kappa/2)^2+(\Delta-\Omega_m)^2},
\label{eq:cooling_11}
\end{equation}
such that \(\Gamma_{\mathrm{opt}}=A_--A_+\). An anti-Stokes process annihilates a mechanical phonon and scatters a drive photon to frequency \(\omega_d+\Omega_m\). Conversely, a Stokes process creates a mechanical phonon and scatters a drive photon to frequency \(\omega_d-\Omega_m\). The competition between these processes determines both the cooling rate and the cooling limit. Consequently, retaining only the additional damping while neglecting Stokes-induced fluctuations does not provide a complete description of the quantum steady-state occupation.

The linearized radiation-pressure fluctuation force is
\[
\hat F=\frac{\hbar G}{x_{\mathrm{zpf}}}
(\hat d+\hat d^\dagger).
\]
Treating the cavity fluctuations in the absence of mechanical feedback as an effective noise bath, the unsymmetrized force-noise spectrum,
\(S_{FF}(\omega)=\int dt\,e^{i\omega t}
\langle\hat F(t)\hat F(0)\rangle\),
is
\begin{equation}
S_{FF}(\omega)
=
\frac{\hbar^2G^2\kappa}{x_{\mathrm{zpf}}^2}
\left[
(n_c+1)|\chi_c(\omega)|^2
+n_c|\chi_c(-\omega)|^2
\right].
\label{eq:cooling_12}
\end{equation}
The noise evaluated at positive and negative mechanical frequencies determines the downward and upward transition coefficients, respectively:
\begin{equation}
\begin{aligned}
W_\downarrow
&=\frac{x_{\mathrm{zpf}}^2}{\hbar^2}
S_{FF}(+\Omega_m)
=(n_c+1)A_-+n_cA_+,\\[4pt]
W_\uparrow
&=\frac{x_{\mathrm{zpf}}^2}{\hbar^2}
S_{FF}(-\Omega_m)
=(n_c+1)A_++n_cA_-.
\end{aligned}
\label{eq:cooling_13}
\end{equation}
For a mechanical number state containing \(n\) phonons, the downward and upward transition rates are \(nW_\downarrow\) and \((n+1)W_\uparrow\), respectively. Their coefficients satisfy \(W_\downarrow-W_\uparrow=A_--A_+\), while \(W_\uparrow\) retains the finite contribution \(A_+\) even when \(n_c=0\). This contribution originates from spontaneous Stokes scattering driven by electromagnetic vacuum fluctuations and sets the quantum backaction limit to cooling. \cite{CoolingMarquardt}

In the weak-coupling regime, where the cavity correlation time is short compared with the timescale of mechanical occupation dynamics, the cavity degree of freedom can be eliminated to obtain a reduced master equation for the mechanical mode. In a frame rotating at the effective mechanical resonance frequency, this equation is
\begin{equation}
\begin{aligned}
\dot{\rho}_m={}&
\left[\gamma_0(n_b+1)+W_\downarrow\right]
\mathcal D[\hat c]\rho_m\\
&+
\left[\gamma_0n_b+W_\uparrow\right]
\mathcal D[\hat c^\dagger]\rho_m,
\end{aligned}
\label{eq:cooling_14}
\end{equation}
where
\[
\mathcal D[\hat o]\rho
=\hat o\rho\hat o^\dagger
-\frac12\hat o^\dagger\hat o\rho
-\frac12\rho\hat o^\dagger\hat o.
\]
Taking the expectation value of \(\hat c^\dagger\hat c\) using Supplementary Equation~\eqref{eq:cooling_14} yields
\begin{equation}
\begin{aligned}
\frac{dn_m}{dt}
&=-\gamma_0(n_m-n_b)
-W_\downarrow n_m
+W_\uparrow(n_m+1)\\
&=-(\gamma_0+\Gamma_{\mathrm{opt}})n_m
+\gamma_0n_b+W_\uparrow.
\end{aligned}
\label{eq:cooling_15}
\end{equation}
Provided that \(\gamma_{\mathrm{eff}}>0\), the steady-state mechanical occupation is
\begin{equation}
\boxed{
\begin{aligned}
n_m^{\mathrm{ss}}
&=
\frac{
\gamma_0n_b+A_+
+(A_-+A_+)n_c
}{
\gamma_0+A_--A_+
}\\[4pt]
&=
\frac{
\gamma_0n_b+\Gamma_{\mathrm{opt}}n_c
+(2n_c+1)A_+
}{
\gamma_0+\Gamma_{\mathrm{opt}}
}.
\end{aligned}
}
\label{eq:cooling_16}
\end{equation}
This expression includes contributions from the mechanical thermal bath, cavity thermal noise, and quantum backaction heating. In the cooling regime, \(\Gamma_{\mathrm{opt}}>0\), the effective occupation of the electromagnetic backaction bath can be defined as
\[
n_{\mathrm{opt}}
=\frac{W_\uparrow}{\Gamma_{\mathrm{opt}}}
=n_c+(2n_c+1)\frac{A_+}{\Gamma_{\mathrm{opt}}},
\]
which allows the steady-state occupation to be written as
\begin{equation}
n_m^{\mathrm{ss}}
=
\frac{\gamma_0n_b+
\Gamma_{\mathrm{opt}}n_{\mathrm{opt}}}
{\gamma_0+\Gamma_{\mathrm{opt}}}.
\label{eq:cooling_17}
\end{equation}
The mechanical steady state is thus determined by competition between the intrinsic mechanical bath and the effective electromagnetic bath generated by the drive, weighted by their respective energy exchange rates. For fixed bath occupations, increasing the electromagnetic damping reduces the mechanical occupation only when \(n_{\mathrm{opt}}<n_b\). \cite{CoolingWilson2008}

\subsection*{Cooling limits and thermal relaxation}

In the resolved-sideband limit, \(\kappa\ll\Omega_m\), with the drive tuned to the red sideband, \(\Delta=-\Omega_m\), the scattering coefficients satisfy \(A_-\simeq4G^2/\kappa\) and \(A_+\ll A_-\). If Stokes heating is negligible compared with the remaining noise contributions, Supplementary Equation~\eqref{eq:cooling_16} reduces to
\begin{equation}
n_m^{\mathrm{ss}}
\simeq
\frac{\gamma_0n_b+\Gamma_{\mathrm{opt}}n_c}
{\gamma_0+\Gamma_{\mathrm{opt}}}
=
\frac{n_b+Cn_c}{1+C},
\qquad
C\equiv\frac{\Gamma_{\mathrm{opt}}}{\gamma_0}
\simeq\frac{4G^2}{\kappa\gamma_0}.
\label{eq:cooling_18}
\end{equation}
Here, \(C\) is the cooling cooperativity. When cavity thermal fluctuations are negligible, \(n_m^{\mathrm{ss}}\simeq n_b/(1+C)\). For finite \(n_c\), however, thermal fluctuations of the electromagnetic bath continue to limit the mechanical occupation even when the contribution from the mechanical bath is strongly suppressed. Retaining Stokes scattering and defining \(n_{\mathrm{qba}}=A_+/(A_--A_+)\), the quantum backaction occupation at exact red-sideband detuning is
\begin{equation}
n_{\mathrm{qba}}\big|_{\Delta=-\Omega_m}
=\left(\frac{\kappa}{4\Omega_m}\right)^2.
\label{eq:cooling_19}
\end{equation}
Optimizing the detuning to minimize the backaction occupation for a vacuum electromagnetic bath gives
\begin{equation}
\Delta_{\mathrm{opt}}
=-\sqrt{\Omega_m^2+\left(\frac{\kappa}{2}\right)^2},
\qquad
n_{\mathrm{qba,min}}
=\frac12
\left[
\sqrt{1+\left(\frac{\kappa}{2\Omega_m}\right)^2}-1
\right].
\label{eq:cooling_20}
\end{equation}
For \(\kappa/\Omega_m\ll1\), Supplementary Equation~\eqref{eq:cooling_20} approaches \((\kappa/4\Omega_m)^2\). These limits characterize the effective cooling temperature of the electromagnetic bath itself. The actual mechanical occupation also includes the residual mechanical bath contribution in Supplementary Equation~\eqref{eq:cooling_16}.

The mechanical bath occupation follows the Bose-Einstein distribution,
\begin{equation}
n_b(T_b)
=\frac{1}{\exp(\hbar\Omega_m/k_BT_b)-1}.
\label{eq:cooling_21}
\end{equation}
In the limit \(k_BT_b\gg\hbar\Omega_m\), this becomes \(n_b\simeq k_BT_b/(\hbar\Omega_m)\). With the drive switched off and the mechanical mode fully thermalized with its environment, the initial phonon occupation is \(n_{\mathrm{init}}=n_b(T_b)\). After the drive is applied, the steady-state occupation is determined by the energy balance equation. If the drive also changes the local bath temperature, the corresponding power-dependent occupation \(n_b(P)\) must be used. The mechanical bath occupation and the occupation of the cooled mechanical mode therefore represent distinct physical quantities. For fixed drive conditions and bath parameters, the solution of Supplementary Equation~\eqref{eq:cooling_15} is
\begin{equation}
n_m(t)=n_m^{\mathrm{ss}}
+\left[n_m(0)-n_m^{\mathrm{ss}}\right]
e^{-\gamma_{\mathrm{eff}}t}.
\label{eq:cooling_22}
\end{equation}
The deviation of the mechanical energy from its steady-state value thus decays at rate \(\gamma_{\mathrm{eff}}\), whereas the amplitude envelope of a small coherent mechanical oscillation decays at rate \(\gamma_{\mathrm{eff}}/2\). The full width at half maximum of the mechanical resonance is \(\gamma_{\mathrm{eff}}\) when expressed in angular frequency, or \(\gamma_{\mathrm{eff}}/(2\pi)\) when expressed in ordinary frequency. This relation connects time-domain decay measurements to frequency-domain linewidth measurements.

\subsection*{Mechanical spectra and occupation normalization}

The phonon occupation can also be expressed directly in terms of the mechanical fluctuation spectrum. For a single mechanical mode in a phase-insensitive steady state within the weak-coupling approximation, we define \(\delta=\omega-\Omega_{\mathrm{eff}}\) and introduce the slowly varying operator \(\tilde c(t)\), obtained by removing the rapid mechanical rotation. Its normally ordered correlation spectrum is
\begin{equation}
\mathcal S_m(\delta)
\equiv
\int_{-\infty}^{+\infty}d\tau\,
e^{i\delta\tau}
\langle\tilde c^\dagger(0)\tilde c(\tau)\rangle
=
\frac{\gamma_{\mathrm{eff}}n_m^{\mathrm{ss}}}
{\delta^2+(\gamma_{\mathrm{eff}}/2)^2}.
\label{eq:cooling_23}
\end{equation}
Using
\[
\int_{-\infty}^{+\infty}
\frac{d\delta}{2\pi}
\frac{\gamma_{\mathrm{eff}}}
{\delta^2+(\gamma_{\mathrm{eff}}/2)^2}=1,
\]
we obtain
\begin{equation}
\boxed{
n_m^{\mathrm{ss}}
=
\int_{-\infty}^{+\infty}
\frac{d\delta}{2\pi}\,
\mathcal S_m(\delta).
}
\label{eq:cooling_24}
\end{equation}
Supplementary Equation~\eqref{eq:cooling_24} establishes that the integrated, properly normalized, normally ordered mechanical fluctuation spectrum equals the mean phonon occupation. Because the peak height depends on both the occupation and the linewidth, changes in peak height alone do not determine changes in phonon occupation when the damping varies with drive power.

For displacement measurements, the operator ordering used to define the spectral density must also be specified. Defining the two-sided, unsymmetrized spectrum of displacement fluctuations as
\(S_{xx}(\omega)=\int dt\,e^{i\omega t}
\langle\hat x(t)\hat x(0)\rangle\),
we obtain, for a high mechanical quality factor and a weakly renormalized mechanical frequency,
\begin{equation}
S_{xx}(\omega)
=
x_{\mathrm{zpf}}^2
\left[
\frac{\gamma_{\mathrm{eff}}(n_m^{\mathrm{ss}}+1)}
{(\omega-\Omega_{\mathrm{eff}})^2+
(\gamma_{\mathrm{eff}}/2)^2}
+
\frac{\gamma_{\mathrm{eff}}n_m^{\mathrm{ss}}}
{(\omega+\Omega_{\mathrm{eff}})^2+
(\gamma_{\mathrm{eff}}/2)^2}
\right].
\label{eq:cooling_25}
\end{equation}
The unequal weights of the positive- and negative-frequency components arise from the mechanical commutation relation. For the symmetrized displacement spectrum,
\(\bar S_{xx}(\omega)=[S_{xx}(\omega)+S_{xx}(-\omega)]/2\),
integration gives the displacement variance,
\[
\langle(\delta x)^2\rangle
=
\int_{-\infty}^{+\infty}
\frac{d\omega}{2\pi}\,
\bar S_{xx}(\omega)
=
x_{\mathrm{zpf}}^2(2n_m^{\mathrm{ss}}+1).
\]
The mean phonon occupation is therefore
\begin{equation}
\boxed{
n_m^{\mathrm{ss}}
=
\frac{1}{2x_{\mathrm{zpf}}^2}
\int_{-\infty}^{+\infty}
\frac{d\omega}{2\pi}\,
\bar S_{xx}(\omega)
-\frac12.
}
\label{eq:cooling_26}
\end{equation}
The term \(1/2\) accounts for zero-point motion. Accordingly, the normally ordered mechanical spectrum, the unsymmetrized displacement spectrum, and the symmetrized displacement spectrum obey different area-normalization relations. These definitions must be distinguished when converting a measured spectral area into a phonon occupation.

\subsection*{Output sidebands, noise correlations and validity}

Mechanical fluctuations modulate the cavity resonance frequency and are transduced into sidebands of the output microwave field. For the detection port, the input-output relation is
\begin{equation}
\hat d_{\mathrm{out}}
=\hat d_{\mathrm{in}}
-\sqrt{\kappa_{\mathrm{det}}}\,\hat d,
\qquad
\eta_{\mathrm{out}}
=\frac{\kappa_{\mathrm{det}}}{\kappa}.
\label{eq:cooling_27}
\end{equation}
For a drive on the red sideband in the resolved-sideband and weak-coupling regimes, with approximately vacuum electromagnetic inputs, the cavity response can be treated as constant over the narrow mechanical linewidth. The mechanically generated anti-Stokes output field is then approximately
\(-i\sqrt{\eta_{\mathrm{out}}\Gamma_{\mathrm{opt}}}\,\tilde c\).
The anti-Stokes sideband spectrum, normalized to output photon flux, is consequently
\[
\mathcal S_{\mathrm{out}}^{\mathrm{AS}}(\delta)
\simeq
\eta_{\mathrm{out}}\Gamma_{\mathrm{opt}}
\frac{\gamma_{\mathrm{eff}}n_m^{\mathrm{ss}}}
{\delta^2+(\gamma_{\mathrm{eff}}/2)^2}.
\]
Its integrated photon flux satisfies
\begin{equation}
\Phi_{\mathrm{AS}}
=
\int\frac{d\delta}{2\pi}\,
\mathcal S_{\mathrm{out}}^{\mathrm{AS}}(\delta)
\simeq
\eta_{\mathrm{out}}\Gamma_{\mathrm{opt}}n_m^{\mathrm{ss}}.
\label{eq:cooling_28}
\end{equation}
More generally, within the weak-scattering approximation and for a vacuum electromagnetic background, the anti-Stokes and Stokes sideband photon fluxes are
\begin{equation}
\Phi_{\mathrm{AS}}
=\eta_{\mathrm{AS}}A_-n_m,
\qquad
\Phi_{\mathrm{S}}
=\eta_{\mathrm{S}}A_+(n_m+1),
\label{eq:cooling_29}
\end{equation}
where \(\eta_{\mathrm{AS}}\) and \(\eta_{\mathrm{S}}\) denote the collection efficiencies of the respective sidebands. The mechanical occupation can therefore be inferred from the integrated output sidebands when the scattering rates and detection transfer coefficients are known. If both sidebands probe the same mechanical state and their frequency-dependent responses have been corrected, one may define
\begin{equation}
R=
\frac{\Phi_{\mathrm{S}}/(\eta_{\mathrm{S}}A_+)}
{\Phi_{\mathrm{AS}}/(\eta_{\mathrm{AS}}A_-)}
=\frac{n_m+1}{n_m},
\qquad
n_m=\frac{1}{R-1}.
\label{eq:cooling_30}
\end{equation}
This relation reflects the quantum asymmetry between phonon creation and annihilation processes and provides the basis for sideband-asymmetry thermometry. \cite{CoolingWilson2007}

When cavity thermal noise is appreciable, or when the drive contains additional classical fluctuations, the output spectrum includes both electromagnetic noise transmitted directly to the detector and the field scattered by mechanical motion driven by that same noise through radiation pressure. Because these contributions share a common origin, they are generally correlated. The output spectrum therefore cannot, in general, be represented as an independent background plus a positive peak proportional to the mechanical displacement spectrum. For example, writing a linear detection signal in frequency space as \(\hat I=\hat I_{\mathrm{imp}}+\mathcal K\hat x\), its symmetrized spectrum takes the form
\begin{equation}
\bar S_{II}(\omega)
=
\bar S_{\mathrm{imp}}(\omega)
+
|\mathcal K(\omega)|^2\bar S_{xx}(\omega)
+
2\,\mathrm{Re}
\left[
\mathcal K(\omega)
\bar S_{xI_{\mathrm{imp}}}(\omega)
\right].
\label{eq:cooling_31}
\end{equation}
The final term describes correlations between the measurement imprecision and the mechanical motion. These correlations can suppress or enhance the spectral feature near the mechanical resonance, producing noise squashing or anti-squashing. They modify the appearance of the mechanical contribution in the output spectrum, while the actual mechanical occupation remains defined by \(\langle\hat c^\dagger\hat c\rangle\). When such correlations are significant, the full output spectrum must be calculated by solving Supplementary Equations~\eqref{eq:cooling_5} and \eqref{eq:cooling_27} together before relating the measured spectral area to the phonon occupation. \cite{CoolingNoise}

The analytical cooling expressions above apply to linearized dynamics near a stable operating point and to the weak-coupling regime in which the cavity can be treated as an effective noise bath. In particular, the use of a single mechanical Lorentzian and adiabatic cavity elimination requires the effective mechanical linewidth to be much smaller than the cavity linewidth, with no appreciable hybridization of the cavity and mechanical modes. When the enhanced coupling becomes sufficiently strong that these approximations no longer hold, the full coupled response must be retained or the steady-state covariance matrix must be evaluated. Defining the dimensionless mechanical quadratures as \(\hat Q_m=(\hat c+\hat c^\dagger)/\sqrt2\) and \(\hat P_m=(\hat c-\hat c^\dagger)/(i\sqrt2)\), the mean phonon occupation of fluctuations about the mean displacement is always given by
\begin{equation}
n_m=
\frac{\langle\hat Q_m^2\rangle+
\langle\hat P_m^2\rangle-1}{2}.
\label{eq:cooling_32}
\end{equation}
This definition remains valid even when the mechanical spectrum can no longer be described by a single Lorentzian.

\subsection*{Measurement records and fitting procedures}\label{sec:si_cooling_fits}

\paragraph*{Cavity power reflectance}
The cavity reflectance measurements comprise 41 acquisitions at 30 source-power settings from $-24$ to $19$ dBm. At each power, the complex responses are interpolated onto a common absolute-frequency grid and averaged with equal weight. The averaged complex response is then fitted using
\begin{equation}
r(f)=B(f)e^{i\theta(f)}\left[1-\frac{2\eta_f e^{i\phi}}{1+2i(f-f_c)/[\kappa/(2\pi)]}\right],
\qquad R(f)=|r(f)|^2.
\label{eq:cooling_reflection}
\end{equation}
Here $B(f)$ and $\theta(f)$ describe the slowly varying background and phase delay; $\eta_f$ and $\phi$ parameterize coupling and resonance asymmetry. The fit uses both real and imaginary components and excludes a $\pm3$ kHz interval around the acquisition sweep centre to avoid the narrow mechanically induced feature. The power reflectance is the squared magnitude of the complex response. Frequency offsets are relative to the fitted cavity frequency. At 15 dBm, the fit to the averaged response gives $\kappa/(2\pi)=18.06$ kHz.

\paragraph*{Mechanical ringdowns}
The mechanical ringdown measurements comprise 131 acquisitions at the same 30 power settings. Each record is normalized by its initial driven amplitude and aligned to the start $t_0$ of its selected decay window. The common fitting interval excludes switching transients and the late-time noise floor. For the energy-decay rate $\gamma_{\mathrm{eff}}$, ideal amplitude and excess-energy envelopes obey
\begin{equation}
A(t)=A_0e^{-\gamma_{\mathrm{eff}}(t-t_0)/2},\qquad
E(t)-E_{\mathrm{ss}}=[E(t_0)-E_{\mathrm{ss}}]e^{-\gamma_{\mathrm{eff}}(t-t_0)}.
\label{eq:cooling_ringdown}
\end{equation}
Below 7 dBm, normalized squared amplitudes are averaged and fitted to an exponential energy decay plus a constant floor. At 7 dBm and above, normalized amplitudes are averaged and fitted to an exponential amplitude decay plus an offset. The fitted total linewidth $\gamma_{\mathrm{eff}}/(2\pi)$ increases from 0.125 Hz at $-24$ dBm to 790 Hz at 19 dBm and is 334.09 Hz at 15 dBm. The optomechanical damping is obtained from $\Gamma_{\mathrm{opt}}=\gamma_{\mathrm{eff}}-\gamma_0$.

\paragraph*{Centred and averaged output spectra}
The output noise measurements comprise 108 spectral acquisitions at 25 power settings from $-22$ to 17 dBm. Individual spectra are shifted to their fitted centres when the spectral feature is resolved; otherwise a common reference is used. The shifted spectra are interpolated over their common frequency interval, averaged with equal weight and refitted.

The fits retain the calibrated correlated-noise model with fixed added noise $n_{\mathrm{add}}=15$. In the fitting convention, the model can be written as
\begin{equation}
S_{\mathrm{fit}}(\delta f)=A\left\{n_{\mathrm{add}}+4\eta\left[n_cL_\kappa(\delta f)+\left(\frac{g_{\mathrm{int}}}{g_{\mathrm{eff}}}n_b-\left(2-\frac{g_{\mathrm{opt}}}{g_{\mathrm{eff}}}\right)n_c\right)L_m(\delta f)\right]\right\},
\label{eq:cooling_voigt}
\end{equation}
where $\delta f=f-f_{\mathrm{center}}$, $\kappa_f=\kappa/(2\pi)$, $g_{\mathrm{int}}=\gamma_0/(2\pi)$, $g_{\mathrm{opt}}=\Gamma_{\mathrm{opt}}/(2\pi)$, $g_{\mathrm{eff}}=g_{\mathrm{int}}+g_{\mathrm{opt}}$, $L_\kappa=\kappa_f^2/(\kappa_f^2+4\delta f^2)$ and $L_m=g_{\mathrm{opt}}g_{\mathrm{eff}}/(g_{\mathrm{eff}}^2+4\delta f^2)$. The scale $A$ converts the model to the measured PSD units. The calibration and linewidth inputs are held fixed while the bath occupations are fitted with nonnegative constraints. The mechanical occupation is $n_m=(g_{\mathrm{int}}n_b+g_{\mathrm{opt}}n_c)/g_{\mathrm{eff}}$. At 15 dBm, the fitted occupation is $n_m=0.579$, rounded to 0.58 in the main text. Dip-like spectral features arise from noise correlations and do not imply negative mechanical occupations.

\bigskip
\bibliography{supplementary_references}